\documentclass[aps,prb,reprint,amsmath,amssymb,longbibliography,nofootinbib,floatfix]{revtex4-2}
\usepackage{graphicx,booktabs,bm,xcolor,microtype}
\definecolor{ink}{HTML}{153449}
\usepackage[colorlinks,allcolors=ink,pdfencoding=auto]{hyperref}
\graphicspath{{figures/}}
\newcommand{\pubref}[2]{\href{https://doi.org/#1}{#2}}

\newcommand{\slp}{\ensuremath{\mathrm{meV}\,\text{\AA}}}

\newcommand{\mb}{\mu_{\mathrm B}}
\newcommand{\A}{\text{\AA}}
\newcommand{\rr}{\mathbf r}
\newcommand{\qq}{\mathbf q}
\newcommand{\kk}{\mathbf k}
\newcommand{\RR}{\mathbf R}
\newcommand{\mm}{\mathbf m}
\newcommand{\vv}{\mathbf v}
\newcommand{\ddm}{\mathbf d}
\newcommand{\ttt}{\mathbf t}
\newcommand{\half}{\tfrac12}
\newcommand{\rig}{\mathrm{rig}}
\newcommand{\Fe}{\mathrm{Fe}}
\newcommand{\Rh}{\mathrm{Rh}}
\newcommand{\ku}{\ensuremath{\mathrm{meV/rad^2}}}

\newcommand{\wideplot}[3]{\begin{figure*}[!tp]\centering\includegraphics[width=.95\textwidth]{#1.pdf}\caption{#2}\label{#3}\end{figure*}}
\begin{document}
\title{Tetragonal strain dependence of Fe exchange and noncollinear Rh spin density in FeRh}
\author{Weiyi Xia}
\author{Cai-Zhuang Wang}
\author{Vladimir Antropov}
\affiliation{Ames National Laboratory, Ames, Iowa 50011, USA}
\begin{abstract}
We investigate how tetragonal strain modifies magnetic exchange and the spin density on Rh in antiferromagnetic FeRh. Although the net Rh moment vanishes, the equilibrium spin density exhibits intra-atomic antiferromagnetic order. Hybridization with oppositely polarized Fe neighbors produces regions of opposite spin polarization within the same Rh atom. When the Fe moments tilt, the spin density within Rh can become noncollinear even for spin waves whose symmetry forbids a net Rh moment. Independent noncollinear calculations reproduce the predicted reflection symmetry of this response. This internal rearrangement and the relative tilts of the Fe orbital moments lower the energy cost of a spin wave. Tetragonal elongation at fixed volume reverses the nearest-neighbor Fe exchange along the tetragonal axis even when both relaxations are restricted. The axial bond becomes ferromagnetic while adjacent staggered Fe planes remain antiferromagnetically coupled. Under compression, a competing collinear state can lie lower in energy even though the projected small-rotation curvature is positive. A single set of bilinear exchange parameters for fixed Fe moments cannot reproduce both the projected curvatures and the calculated collinear energy differences.
\end{abstract}
\maketitle
\section{Introduction}
When several exchange interactions compete, nearest-neighbor (NN) Fe pairs along the tetragonal axis can favor parallel alignment while adjacent Fe planes remain antiferromagnetically coupled. A second distinction matters when two magnetic structures are close in energy. The exchange parameters obtained from small rotations describe the initial cost of leaving one structure. Whether they also give the energy difference between the two structures depends on how the electronic state changes during rotation.

Fallot and Hocart~\cite{fallot} observed the transition from antiferromagnetic (AFM) to ferromagnetic (FM) order on heating ordered FeRh. In nearly equiatomic alloys the Fe moment remains close to $3\,\mb$ through the transition near 350~K. The Rh moment, zero in the AFM phase, reaches about $1\,\mb$ in the FM phase~\cite{kouvel,shirane}. The spin-wave spectra measured in both phases~\cite{castets} probe the restoring forces for small rotations in each state.

Strain changes the relative energies of magnetic structures in FeRh~\cite{cherifi,elastic,kim}. We consider a volume-preserving tetragonal distortion of the ideal B2 lattice. We follow the $G$-type antiferromagnet under both elongation and compression, including distortions at which a different collinear order has a lower calculated energy.

Sandratskii and Mavropoulos~\cite{sand11} found an internal spin polarization on Rh due to hybridization with oppositely polarized Fe states. Sandratskii and Buczek~\cite{sand12} calculated the Rh moment induced by a spin wave. For some wave vectors its amplitude reached about 18\% of the amplitude on the first Fe sublattice. Even without spin--orbit coupling (SOC), the induced spin density can become noncollinear within an atom~\cite{intraatomic}. We study how this internal response affects exchange and spin waves under tetragonal strain when symmetry forbids a net transverse Rh moment.

We use the inverse transverse susceptibility to identify the bonds responsible for the strain splitting of the Fe modes. Comparing their initial rotation energies with the total energies of the corresponding collinear states tests the bilinear exchange model. By constraining the spin density separately on Fe and Rh, we distinguish the energy gained by relative tilts of the Fe orbital spins from that gained by redistributing spin within Rh.

\section{Magnetic structures and transverse response}
\subsection{Magnetic order at fixed volume}

In units of $(a,a,c)$ the Fe sites are at $\mathbf n=(n_x,n_y,n_z)$ and the Rh sites at $\mathbf n+(\half,\half,\half)$. We give wave vectors in units of $(2\pi/a,2\pi/a,2\pi/c)$. The sign of the Fe spin in the $G$ state is $\sigma^G_{\mathbf n}=(-1)^{n_x+n_y+n_z}$, with $G=(\half,\half,\half)$. In the absence of SOC, spatial operations can act independently of spin.

The chemical wave vectors $X=(\half,0,0)$ and $M_{yz}=(0,\half,\half)$ differ by $G$ modulo a reciprocal lattice vector. They therefore fold to the same magnetic wave vector, as do $Z=(0,0,\half)$ and $M_{xy}=(\half,\half,0)$. Each pair describes two independent static tilt patterns.

For the collinear $X$ state the signs of the Fe spins are $(-1)^{n_x}$, and for $Z$ they are $(-1)^{n_z}$. We use the same letters for the corresponding infinitesimal transverse modulations of $G$. We distinguish their curvatures $K_X,K_Z$ from the total energies $E_X,E_Z$ of the independently relaxed collinear states.

\begin{figure*}[!tp]\centering
\includegraphics[width=.83\textwidth]{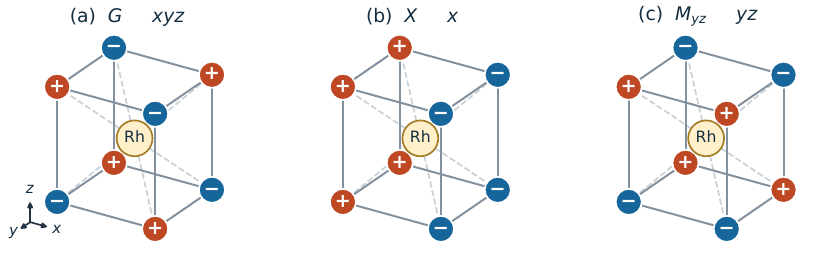}\\[1mm]
\includegraphics[width=.87\textwidth]{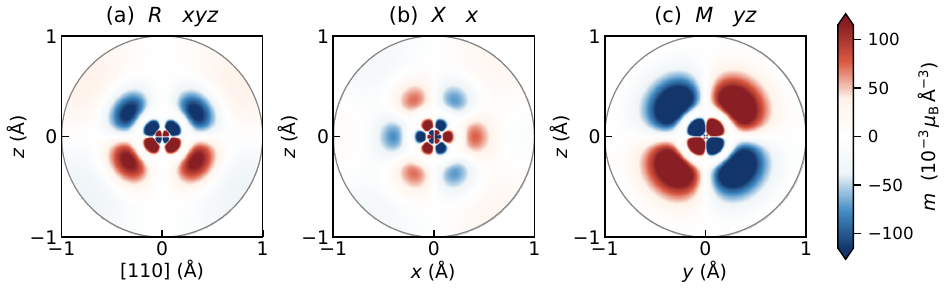}
\caption{Fe spin arrangements around Rh and collinear spin densities in cubic FeRh. The signs indicate the Fe spin projections along a common axis. The same corner is positive in each panel. The lower panels show independent collinear calculations for (a) $G$ (cubic $R$), (b) $X$, and (c) $M_{yz}$ (labeled $M$) in the $[110]$--$z$, $xz$, and $yz$ planes, respectively. The polynomials give the lowest-order angular functions allowed by symmetry at Rh.}
\label{fig:eq}
\end{figure*}

In the cubic $G$ state the spin density about Rh is odd in each coordinate. Its leading angular component is proportional to $xyz$ [Fig.~\ref{fig:RhG}]. The eight lobes point toward the eight Fe neighbors and alternate in sign. A uniform rotation preserves the three nodal planes. The collinear $X$ and $M_{yz}$ states in Fig.~\ref{fig:eq} illustrate different spatial symmetries. The transverse susceptibility determines the amplitudes of these patterns for small tilts about $G$.

\wideplot{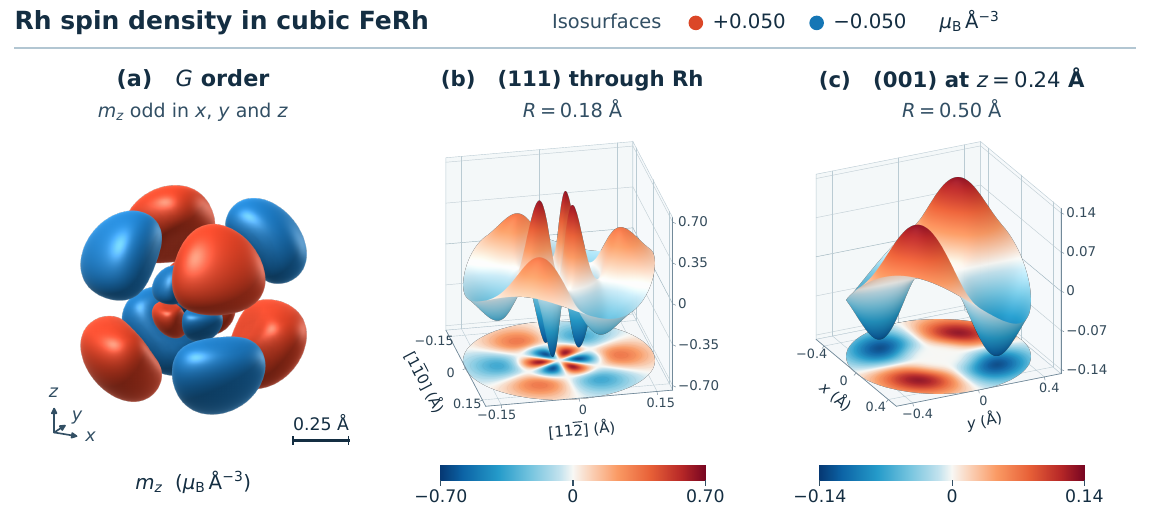}{Equilibrium spin density around Rh in cubic $G$-type FeRh. (a) Isosurfaces of $m_z$ at $\pm0.050\,\mb\,\A^{-3}$. (b) The three nodal planes through Rh intersect the (111) section along three lines, giving six sectors of alternating sign. (c) In the section at $z=0.24\,\A$, the nodes at $x=0$ and $y=0$ divide the disk into four quadrants. Height and color give $m_z$ on a linear scale that differs between (b) and (c). The maps below the surfaces show the same sections.}{fig:RhG}

\subsection{Electronic structure}

We calculate the spin-polarized electronic structure with the Perdew--Burke--Ernzerhof (PBE) functional~\cite{pbe} and the projector augmented-wave (PAW) method~\cite{paw,dalcorso} in Quantum ESPRESSO (QE)~\cite{qe}. We vary $\eta=c/a$ from 0.90 to 1.20 at fixed $a^2c=(2.990\,\A)^3$ and follow the collinear $G$ solution even where another order has lower energy. Since $a$ varies as $\eta^{-1/3}$, the nearest Fe--Rh distance $a\sqrt{2+\eta^2}/2$ is stationary at $\eta=1$. The in-plane and axial Fe--Fe distances change to first order in $\eta-1$.

We project the bands onto two $s$ functions, two $p$ shells and five $d$ functions per atom. We calculate the transverse response in this basis and Fourier transform the curvatures to obtain the exchange parameters. Sections S1, S7 and S10 of the Supplemental Material (SM)~\cite{sm} describe the projection, Fourier transform and numerical checks.

In the $G$ state the Fe moment inside a sphere of radius $1.00\,\A$ decreases from $3.015$ to $2.865\,\mb$ between $\eta=1$ and 1.20. In the FM solution the Rh moment in a sphere of the same radius falls from $0.973$ to $0.725\,\mb$. The sphere moments and projected moments use different definitions (SM, Secs.~S1 and S2).

\subsection{Projected susceptibility}

For a small root-mean-square Fe tilt $\theta$, the energy change per formula unit is $\delta E=K(\qq)\theta^2/2$. We write the transverse response to a constraining field as $\delta\mathbf M=\mathbf X\,\delta\mathbf B^c$. The inverse response $\mathbf X^{-1}$ gives the field needed to maintain a prescribed change in moment. At the stationary $G$ state, $K$ is the curvature for a rotation of the Fe moments ($H^M$ in Ref.~\cite{rotpt}), with the normalization given above.

To calculate this curvature at fixed transverse moment~\cite{dederichs,antropov}, we allow the exchange field to rotate. For observables $a,b$ with transverse vertices $V^a,V^b$, the spin-flip sum at $z=\hbar\omega+i\gamma$ is
\begin{equation}
 \Pi_{ab}(\qq,z)=\frac{2}{N_k}\sum_{\kk nj}
 \frac{(f_{n\uparrow}-f_{j\downarrow})V^a_{nj}V^{b*}_{nj}}
 {\epsilon_{j\downarrow}-\epsilon_{n\uparrow}-z}.
 \label{eq:bubble}
\end{equation}
The states $n\uparrow$ and $j\downarrow$ have wave vectors $\kk$ and $\kk+\qq$, respectively. Here $f$ is the Fermi occupation, $\gamma$ is the spectral broadening, and $N_k$ counts the wave vectors in the sum. We evaluate the static limit directly, using $-f'$ for degenerate levels.

For the projected exchange field $B=(H_\downarrow-H_\uparrow)/2$ and site projector $P_i$, the rotation vertex is $\{P_i,B\}/2$. Let $s$ label the spin observables and $\phi$ the field rotations. We obtain $L$ from $\Pi$ by subtracting the equilibrium term $\mathrm{Re\,Tr}(P_i B m_0)$ from the corresponding diagonal element of $\Pi_{\phi\phi}$. Here $m_0$ is the projected ground-state spin matrix and the trace includes an average over the Brillouin zone (BZ). Eliminating the field rotations gives the transverse susceptibility
\begin{equation}
 \mathbf X=L_{ss}-L_{s\phi}L_{\phi\phi}^{-1}L_{\phi s}.
 \label{eq:rot}
\end{equation}
A uniform rotation costs no energy, so the transverse susceptibility diverges. At this Goldstone mode we evaluate the inverse Fe response directly from the Fe block of $L^{-1}$ (SM, Sec.~S1). The rotation vertices restrict how $B$ can vary even when all spin amplitudes can relax (Sec.~\ref{sec:scale}).

\subsection{Constraints on Fe and Rh}
At fixed total Fe tilt we allow the transverse Fe orbital spins to vary independently. For comparison we rotate the projected Fe spin matrix as a whole. We also calculate the field needed to keep selected components of the transverse Rh density at zero. These constraints leave the Fe--Rh hopping unchanged. The unconstrained curvature refers to relaxation within the projected response of Eq.~(\ref{eq:rot}).

Let $F$ denote the Fe observables and $O$ the selected spatial moments of the transverse Rh spin density. After the exchange fields have relaxed, the Fe susceptibility at fixed $O$ is
\begin{equation}
 \mathbf X_{F|O}=\mathbf X_{FF}-\mathbf X_{FO}\mathbf X_{OO}^{-1}\mathbf X_{OF},\quad
 H=(\mathbf X_{F|O})^{-1}.
 \label{eq:schur}
\end{equation}
The second term subtracts the Fe response mediated by $O$. We first fix the net transverse moment in a Rh sphere of radius $1.00\,\A$ at zero. We then fix selected integrals of $r^\ell Y_{\ell m}(\hat{\rr})\,\delta m_\perp(\rr)$ through $\ell=4$ in the same sphere, leaving the equilibrium $xyz$ component free to rotate. We use one radial weight per harmonic unless stated otherwise. The additional curvature relative to fixing only the net moment defines $\Delta K_{\Rh}$.

For one Rh amplitude $O$ with restoring energy $bO^2/2$ and coupling $-g\theta O$ to the Fe tilt, minimizing the energy over $O$ lowers the curvature by $\Delta K_{\Rh}=g^2/b$ for $b>0$.

We represent the equilibrium Fe spin matrix by a vector $\mm$ containing the $s$ and $p$ traces and the full real symmetric $5\times5$ matrix in the $d$ subspace. The vector $\ttt$ selects the diagonal elements whose sum gives the Fe moment $M=\ttt^\dagger\mm$. Let $\vv$ be the transverse response per unit tilt and $H$ the inverse susceptibility for the chosen Rh constraint. At fixed total transverse Fe moment, the orbital spins minimize the energy by adjusting their relative tilts. A rigid rotation requires $\vv=\mm$. The relaxed and rigid curvatures are
\begin{equation}
 K=\min_{\ttt^\dagger\vv=M}\vv^\dagger H\vv
 =\frac{M^2}{\ttt^\dagger H^{-1}\ttt},\quad
 K_{\rig}=\mm^\dagger H\mm .
 \label{eq:rig}
\end{equation}
At the minimum, $H\vv$ is parallel to $\ttt$. The difference $\ddm=\vv-\mm$ has zero trace, so the linear term in $\ddm$ vanishes. The excess curvature for a rigid rotation is
\begin{equation}
 \Delta K_{\Fe}=K_{\rig}-K=\ddm^\dagger H\ddm\geq0 .
 \label{eq:fe}
\end{equation}
The inequality requires stability against changes in orbital spin density at fixed trace, which we verified on the sampled grids. This test concerns relative transverse tilts and leaves the magnitude of the Fe moment at finite angles undetermined.

\section{Exchange between Fe planes}
\subsection{Exchange parameters about the AFM state}

We calculated the Fe--Fe exchange parameters $J_{ij}$ with the QE interface of the JAMES package, using rotational perturbation theory~\cite{rotpt} and the inverse transverse susceptibility~\cite{antropov,InvMS}. The JAMES package is available from the authors upon request. The real-space parameters $J_{\RR}$ reproduce the calculated energy to second order in the tilts about $G$. For unit Fe spins $\mathbf e_i$ we use the Hamiltonian
\begin{equation}
 {\cal H}=-\tfrac12\sum_{i\ne j}J_{ij}\,\mathbf e_i\cdot\mathbf e_j,
\end{equation}
where positive $J$ favors parallel alignment. With $J_{\mathbf 0}=0$ and $J(\qq)=\sum_{\RR}J_{\RR}\exp(i\qq\cdot\RR)$, the off-site exchange follows from
\begin{align}
 K(\qq)&=J(G)-J(\qq),\nonumber\\
 J_{\RR}&=-\frac{1}{N_q}\sum_{\qq} K(\qq)\,e^{-i\qq\cdot\RR},\quad \RR\ne0.
 \label{eq:exchange}
\end{align}

The phase $\qq\cdot\RR$ includes the reciprocal lattice factors for the chemical cell. The bond index $ijk$ denotes the separation $(ia,ja,kc)$. We Fourier transform the relaxed and constrained curvatures separately on the full chemical grid.

\begin{figure*}[!tp]\centering\includegraphics[width=.97\textwidth]{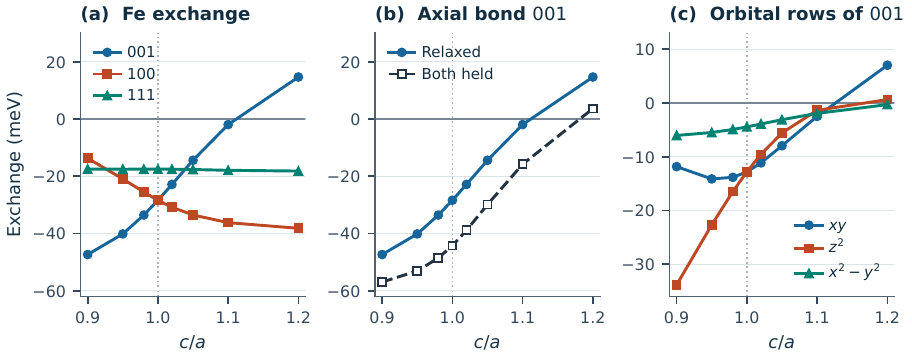}\caption{Fe exchange. (a) Axial and in-plane NN bonds and the body diagonal. (b) Axial bond with and without both constraints. (c) Selected orbital row sums for rigid Fe with Rh free. Positive $J$ favors parallel alignment.}\label{fig:bonds}\end{figure*}

Near the cubic structure, a 1\% increase in $c/a$ raises $J_{001}$ by 2.67 meV and lowers $J_{100}$ by 1.33 meV [Fig.~\ref{fig:bonds}(a)]. The approximate cancellation $2\,\delta J_{100}+\delta J_{001}=0$ is expected to first order for a cubic shell under volume-preserving strain. The axial exchange remains AFM at $\eta=1.10$, with $J_{001}=-1.97$ meV. At $\eta=1.20$ it is FM ($+14.65$ meV), while $J_{100}=-38.20$ meV.

The cubic value is $J_{001}=-28.41$ meV. Since the Fourier sum for this bond samples $K$ throughout the BZ, the softening at $X$ alone cannot determine its sign.

The net coupling between adjacent Fe planes remains AFM even when the $001$ bond becomes FM. At $\eta=1.20$, the four body diagonals to the plane above contribute $4J_{111}=-72.79$ meV. The full adjacent-plane sum along $z$ is $-76.06$ meV for uniform planes and $-33.88$ meV with the alternating weights $(-1)^{i+j}$ appropriate to staggered planes.

\subsection{Strain splitting of the restoring forces}
The two NN exchanges enter the curvatures in different combinations. For the $X$ pattern, neighbors along $x$ remain antiparallel, whereas the relative orientation of neighbors along $y$ and $z$ changes. For the $Z$ pattern, the two basal directions contribute equally. The six NN Fe sites therefore give
\begin{equation}
 K_X^{\rm ax}=-4(J_{100}+J_{001}),\qquad
 K_Z^{\rm ax}=-8J_{100}.
 \label{eq:ax}
\end{equation}
The body diagonals connect antiparallel spins in all three structures $G$, $X$ and $Z$. Their contribution cancels from both curvatures even though $J_{111}$ contributes strongly to the coupling between adjacent planes.

\wideplot{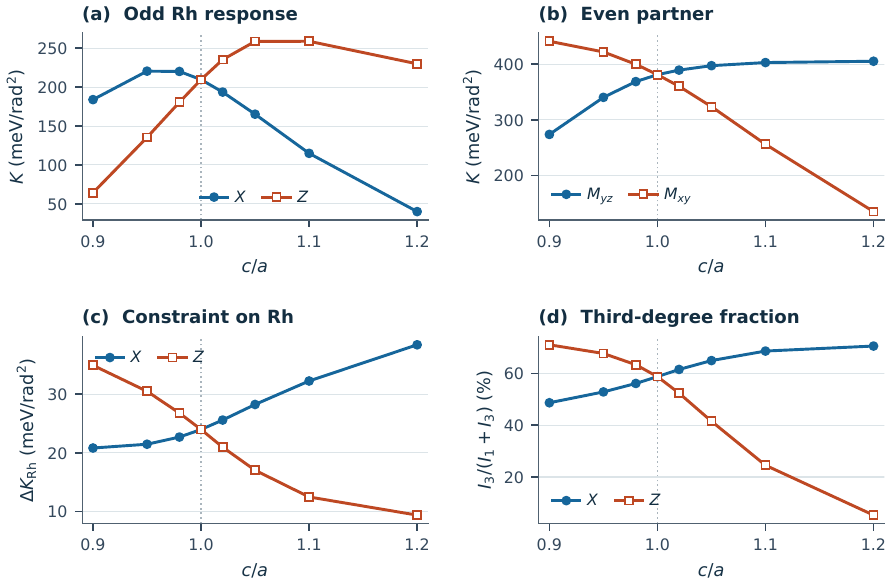}{Static response at fixed volume. Curvatures for (a) $X$ and $Z$ and (b) their respective partners $M_{yz}$ and $M_{xy}$ at the same magnetic wave vectors. (c) Increase in $K_X$ and $K_Z$ on suppressing the odd Rh moments, with one radial weight per harmonic. (d) Fraction of the squared odd Rh spin density in the $\ell=3$ component within $1.00\,\A$. Vertical dotted lines mark cubic FeRh. Lines connect the calculated points.}{fig:split}

Cubic symmetry gives $K_X=K_Z=209.7$ and $K_{M_{yz}}=K_{M_{xy}}=381.2$~\ku. Under elongation $X$ becomes softer than $Z$, whereas its partner $M_{yz}$ becomes stiffer than $M_{xy}$ (Fig.~\ref{fig:split}). Between $\eta=0.98$ and 1.02, $K_Z-K_X$ changes from $-39.5$ to $+41.7$~\ku, while $K_{M_{xy}}-K_{M_{yz}}$ changes from $+31.3$ to $-29.1$~\ku. The corresponding slopes are $+20.3$ and $-15.1$~\ku\ per percentage point of $c/a$.

Near the cubic structure the NN bonds give $4\,\delta(J_{001}-J_{100})=16.0~\ku$ per percentage point of $c/a$. This accounts for about 79\% of the calculated slope of $K_Z-K_X$. At $\eta=1.20$, however, Eq.~(\ref{eq:ax}) gives $K_X^{\rm ax}=94.2~\ku$, more than twice the full curvature. The longer-range interactions become important for the soft mode.

\subsection{Orbital contributions}
We resolve the exchange in the equilibrium Fe orbital basis and separate the correction from relative orbital tilts (SM, Sec.~S19). The orbital contributions depend on the choice of local basis.

Between $\eta=1$ and 1.20, the $xy$ and $3z^2-r^2$ contributions to $J_{001}$ increase by 19.84 and 13.43 meV, respectively. Together they account for 77\% of the total increase of 43.06 meV. The correction from relative Fe orbital tilts changes by only 1.40 meV.

At $\eta=1.20$, pairs of different orbitals among $xy,xz,yz$ contribute $-13.92$ meV to $J_{111}$, accounting for most of the AFM exchange along the body diagonal.

\section{Local stability and competing collinear states}
\subsection{Rotation between two collinear orders}
The curvature $K_Q$ determines the initial cost of turning the spins toward a second order $Q$. To relate it to the energy of the final state, consider a rotation with perpendicular spin components at $G$ and $Q$,
\begin{equation}
 \mathbf e_{\mathbf n}(\alpha)=
 \hat{\mathbf z}\,\sigma_{\mathbf n}^G\cos\alpha+
 \hat{\mathbf x}\,\sigma_{\mathbf n}^Q\sin\alpha ,
 \qquad Q=X,\ Z .
 \label{eq:path}
\end{equation}
Each Fe direction has unit length. The two collinear endpoints are at $\alpha=0$ and $\pi/2$. Without SOC the spin axis of the final state is immaterial.

Inversion through Rh changes $\mathbf n$ to $(1-n_x,1-n_y,1-n_z)$ for the Rh atom at the center of the reference cell. Both signs in Eq.~(\ref{eq:path}) reverse. Inversion followed by time reversal thus preserves the imposed directions for every $\alpha$. On a solution retaining this symmetry, the spin density is odd about Rh and its integral over the Rh sphere vanishes throughout the rotation. The spin density inside the sphere can still change.

For fixed spin lengths and configuration-independent bilinear interactions, the scalar product on each bond is the sum of its $G$ and $Q$ values weighted by $\cos^2\alpha$ and $\sin^2\alpha$. Equation~(\ref{eq:exchange}) then gives
\begin{equation}
 E(\alpha)-E_G=\tfrac12K_Q\sin^2\alpha,\qquad
 E_Q-E_G=\tfrac12K_Q .
 \label{eq:bilinear}
\end{equation}
At fixed $K_Q$ the predicted energy difference is independent of how many neighbor shells enter the bilinear Hamiltonian.

\wideplot{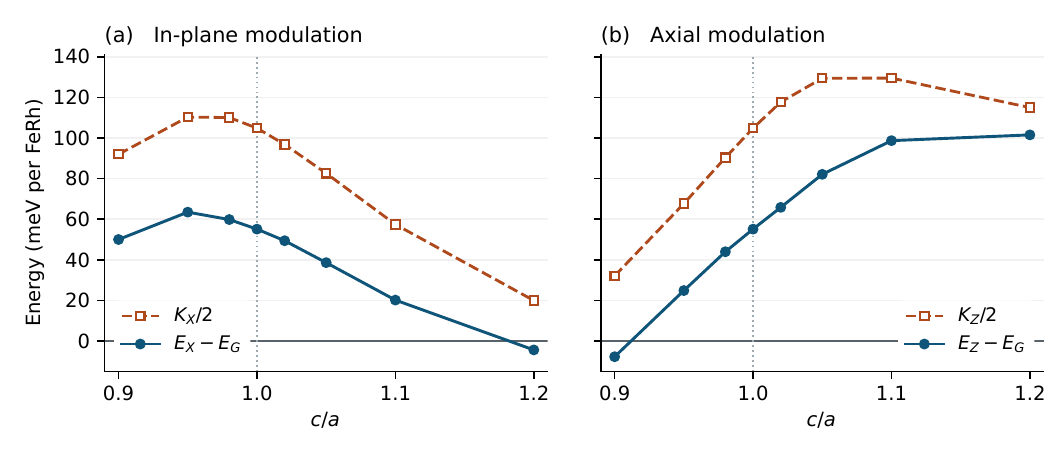}{Energy of the collinear (a) $X$ and (b) $Z$ states relative to $G$ (circles) and the energy inferred from the curvature about $G$ using Eq.~(\ref{eq:bilinear}) (squares). Lines connect the calculated strains. The symbols compare endpoint energies with the initial response about $G$ (SM, Sec.~S2).}{fig:stability}

\subsection{Total energies and curvatures}
In cubic FeRh the $X$ and $Z$ states are equivalent. The curvature predicts an energy cost of 104.9~meV per FeRh for either state, whereas the collinear calculation gives 55.1~meV (Fig.~\ref{fig:stability}). For $M_{xy}$ the discrepancy has the opposite sign. The bilinear estimate is 190.6~meV per FeRh and the collinear energy difference is 204.3~meV (SM, Sec.~S2). A common rescaling of the exchange parameters cannot reproduce both energy differences.

Between $\eta=0.98$ and 1.02, $E_Z-E_X$ increases by 8.07~meV per percentage point of $c/a$, compared with 10.15~meV for $(K_Z-K_X)/2$.

Under compression at $\eta=0.90$, the collinear $Z$ state lies below $G$ even though the projected curvature toward $Z$ is positive. The bilinear model thus predicts the wrong ordering of the two states. The discrepancy persists on both source meshes (SM, Sec.~S2).

At $\eta=1.20$, the collinear $X$ and $G$ states are nearly degenerate. The small difference between their energies is sensitive to BZ sampling, whereas the bilinear estimate exceeds the calculated difference by more than 20~meV per FeRh (SM, Sec.~S2).

\subsection{Local stability and the rotation path}
A positive $K_Q$ means that the $G$ state resists an infinitesimal tilt in that particular direction. If the same continuous energy branch rises initially and ends below $E_G$, it must pass through a maximum. Here the curvature was calculated from a projected susceptibility and the endpoints from independent self-consistent states. Determining an energy barrier or a fourth-order interaction requires energies and torques along the same self-consistent rotation path. Volume relaxation and additional atomic displacements may also affect the ordering~\cite{kim}.

\subsection{Self-consistent test of the $X$ rotation}
At $\eta=1.20$ we constrained the Fe directions along Eq.~(\ref{eq:path}) in noncollinear calculations with the Vienna Ab initio Simulation Package (VASP)~\cite{vasp,hobbs}. The Fe moment magnitudes and the Rh spin density relaxed freely. The mean energy change for opposite tilts is positive for most pairs. At the smallest tilt the odd part exceeds the apparent energy gain in magnitude. Without SOC, a global spin rotation maps one tilt onto the other, so symmetry-related solutions must have equal energies.

The constraining fields give a different slope from the finite difference of the total free energy including the penalty. We therefore cannot infer the infinitesimal $K_X$, a barrier, or a nonlinear exchange interaction from these rotations (SM, Sec.~S24).

The projected curvature depends on which parts of the exchange field rotate. Although the net Rh moment vanishes, the local exchange field on Rh rotates with the Fe spins in a uniform rotation. Omitting its contribution to the uniform-rotation sum reverses the sign of $K_X$ in both the QE and VASP projections (SM, Sec.~S24).

\section{Relaxation of the Fe and Rh spin densities}
\label{sec:sym}
\subsection{Compensation on Rh}

A twofold rotation about the $y$ axis through Rh takes $\mathbf n$ into $\mathbf n'=(1-n_x,n_y,1-n_z)$ on the same Fe sublattice. For $\qq=(\half,t,0)$ this operation reverses the transverse Bloch amplitude on each sublattice. In coordinates centered on Rh the corresponding relations for the phase and spin density are
\begin{align}
 e^{2\pi i\qq\cdot(\mathbf n'-\mathbf n)}&=-1,\nonumber\\
 \delta m_\perp(-x,y,-z)&=-\delta m_\perp(x,y,z).
 \label{eq:sym}
\end{align}
In a Rh volume invariant under this rotation, the transverse moments at symmetry-related points cancel in pairs. The cancellation holds at every frequency for any relative phase of the two Fe amplitudes. The same argument applies when the half-integer component is along $z$ and another component is zero.

We summed over the full cubic BZ at five points on this line. At every energy tested, including 145 meV, the maximum ratio of the net transverse Rh amplitude to the prescribed Fe amplitude was below $4\times10^{-16}$. Off the line, at $(1/8,1/8,1/8)$, the ratio was 0.10 (SM, Sec.~S3).

At $X$, reflection in the plane $x=0$ through Rh reverses the transverse Fe pattern. The Rh response is odd in $x$ and even in $y,z$. At $M_{yz}$ it is odd in $y$ and $z$ separately and even in $x$. The lowest allowed angular functions are therefore $x$ and $yz$, respectively. Precession can mix these patterns while preserving the twofold antisymmetry of Eq.~(\ref{eq:sym}).

The part of the unconstrained transverse Rh density that changes sign with the Fe tilt in the VASP calculations at $\eta=1.20$ has predominantly the predicted $X$ symmetry (SM, Sec.~S24). Both $\ell=1$ and $\ell=3$ harmonics have this parity. Their relative weights require an angular decomposition.

A nonuniform tilt can therefore lift some of the nodes of the equilibrium Rh spin density without inducing a net Rh moment. Figure~\ref{fig:maps} shows the induced spin density close to the Rh nucleus. We normalize the density maps to the two-site tilt $\Theta=\sqrt{2}\,\theta$ (SM, Sec.~S3). At $\eta=1.20$ the $X$ response has additional sign changes on each side of the nodal plane $x=0$ [Fig.~\ref{fig:maps}(b)]. At $Z$ two broad lobes of opposite sign dominate [Fig.~\ref{fig:maps}(c)].

\wideplot{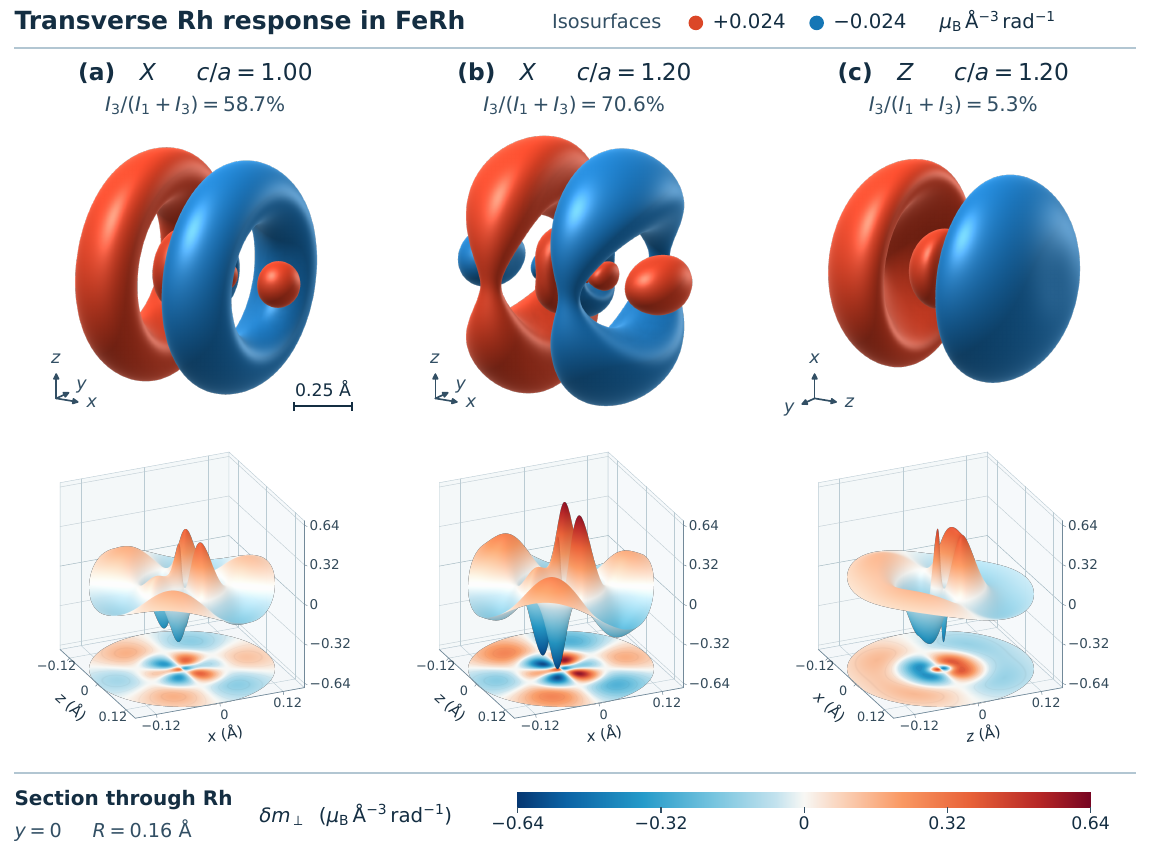}{Static transverse Rh spin density per unit two-site Fe tilt about the $G$ state (SM, Sec.~S3). The upper panels show isosurfaces at $\pm0.024\,\mb\,\A^{-3}\,\mathrm{rad}^{-1}$. The lower panels show $xz$ sections through Rh on disks of radius $0.16\,\A$ with a common linear scale. (a) In cubic FeRh, interchanging $x$ and $z$ maps the $X$ response onto the $Z$ response. At $c/a=1.20$, the density is odd in $x$ for the $X$ modulation (b) and in $z$ for the $Z$ modulation (c). Both net transverse moments vanish. The percentages give the $\ell=3$ fraction of the squared odd density over the full $1.00\,\A$ sphere.}{fig:maps}

At $X$, the transverse components of the four Fe spins on one face normal to $x$ are opposite to those on the other face. Both the transverse exchange field and the induced Rh spin density reverse across $x=0$. Their product is even in $x$, so the energies of the two halves of the Rh sphere add while their moments cancel.

For a single Fe pattern $F$ with relaxed Fe orbitals and zero net Rh moment, the fraction of the static Fe susceptibility lost on fixing the selected Rh amplitudes is
\begin{equation}
 \mathcal R_O=
 \frac{\mathbf X_{FO}\mathbf X_{OO}^{-1}\mathbf X_{OF}}{\mathbf X_{FF}}
 =1-\frac{K}{K_{\rm Rh\,held}} .
 \label{eq:responsefraction}
\end{equation}
Rescaling the moments or taking equivalent linear combinations leaves this fraction unchanged. It can change if we constrain additional harmonics or radial integrals.

\subsection{Contribution of the internal Rh polarization}
At $\eta=1.20$, $K_X$ falls to 40.0~\ku\ while $K_Z$ rises to 230.0~\ku. Suppressing the selected Rh moments nearly doubles $K_X$, raising it by 38.4~\ku, but increases $K_Z$ by only 9.4~\ku. The difference, 29.0~\ku, is the contribution of Rh relaxation to the 190.0~\ku\ splitting. Under compression at $\eta=0.90$, $Z$ is the softer mode and has the larger Rh correction.

Opposite contributions from concentric shells can cancel in a single radial integral. Constraining the integrals at several radii limits this cancellation. In the same elongated cell, fixing one radial integral per selected harmonic leaves a splitting of $161~\ku$. Fixing four cumulative integrals at radii from 0.80 to $1.10\,\A$ raises $K_X$ and $K_Z$ by 211.6 and $107.2~\ku$, leaving a splitting of about $86~\ku$ (SM, Sec.~S5). We use one radial weight per harmonic for the comparison with Fe orbital relaxation.

With one radial weight per harmonic, Eq.~(\ref{eq:responsefraction}) gives $\mathcal R_O=0.103$ at cubic $X$. At $\eta=1.20$ the Rh constraint removes a fraction 0.49 of the static Fe response at $X$ and 0.039 at $Z$. Without SOC the anisotropy depends on the propagation direction and is independent of the spin axis.

\begin{figure}[!htbp]\centering\includegraphics[width=\linewidth]{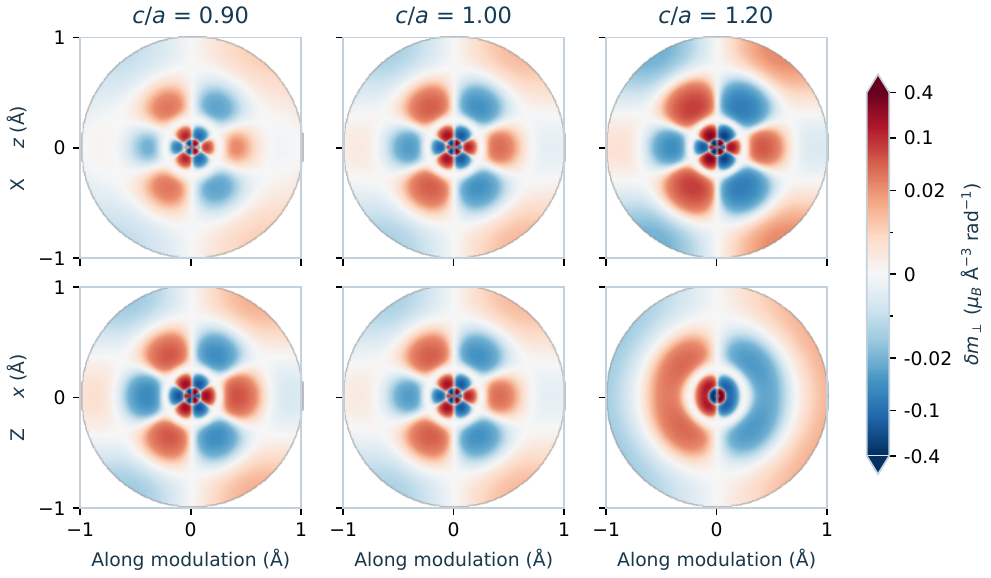}\caption{Rh response per unit $\Theta$ within $1.00\,\A$ of Rh. The horizontal axis follows the modulation, $x$ for $X$ (top) and $z$ for $Z$ (bottom). The scale is linear near zero and logarithmic at larger amplitudes.}\label{fig:centralcuts}\end{figure}

The central sections in Fig.~\ref{fig:centralcuts} show the response out to $1.00\,\A$. Interchanging the axes superposes the two cubic patterns. Under compression the $\ell=3$ fraction is larger at $Z$, while under elongation it is larger at $X$ (SM, Secs.~S4, S5 and S9). Within $1.00\,\A$, the $\ell=3$ fraction of the squared odd response is 58.7\% in cubic FeRh. At $\eta=1.20$ it reaches 70.6\% at $X$ and falls to 5.3\% at $Z$. Constraining the two allowed $\ell=3$ moments at $X$ raises $K_X$ by 34.0~\ku, close to the 38.4~\ku\ obtained for all the selected odd moments. At $Z$ the $\ell=3$ constraint costs only 1.7~\ku.

Figure~\ref{fig:arrows} shows how the spin density within a single Rh atom becomes noncollinear. At points related by $z\to -z$, the equilibrium spin densities are antiparallel. The $X$ modulation adds the same transverse component at both points. Their spins therefore tilt toward the same side, whereas a rigid rotation would keep them antiparallel. Reflection in $x=0$ reverses both components, so the Rh moment still vanishes.

\wideplot{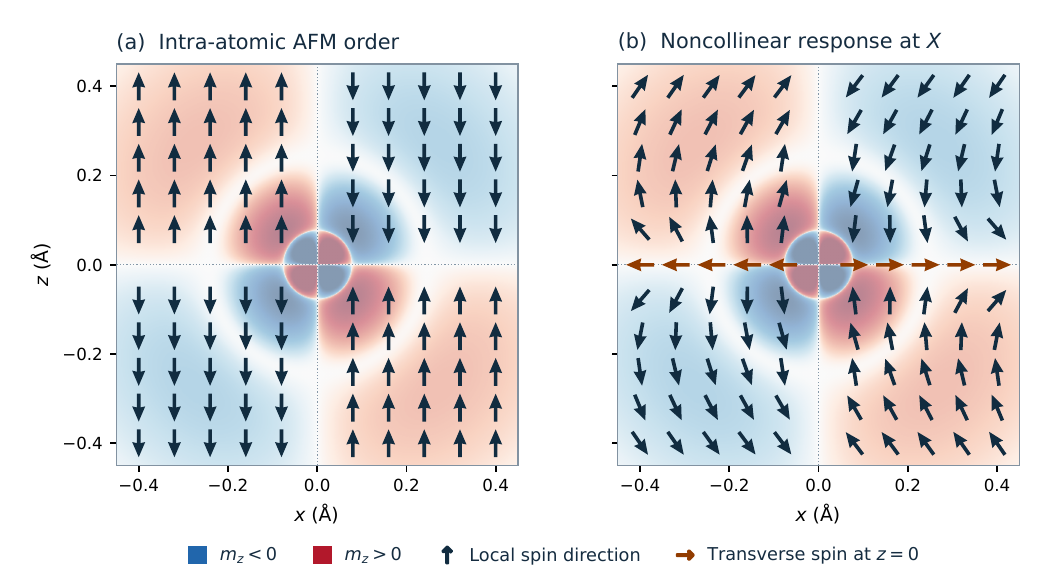}{Local spin directions on Rh in cubic FeRh at $y=0.01\,\A$, just off the nodal plane. Color shows the sign of the equilibrium $m_z$. Equal-length arrows show (a) the equilibrium spin direction and (b) the direction of $(\Theta\,\partial_\Theta m_x,0,m_z)$ for a two-site Fe tilt $\Theta=0.10$ rad in the static projected $X$ mode. At $z=0$ the equilibrium $m_z$ vanishes, leaving a purely transverse response along $x$ to first order (brown arrows). We omit arrows where the spin density vanishes. Near a node a weak transverse polarization can produce a large tilt.}{fig:arrows}

\subsection{Relative tilts of the Fe orbital spins}

As $\eta$ increases from 1 to 1.20, the projected Fe moment decreases only from 3.23 to 3.07\,$\mb$, but the cost of rigid rotation grows. A rigid Fe rotation raises $K_X$ from 209.72 to 217.36~\ku\ in cubic FeRh and from 40.03 to 62.71~\ku\ at $\eta=1.20$.

A common rotation of the Fe orbital moments costs little extra energy near $G$. At $\eta=1.20$ it overestimates the curvature by 2\% at the first sampled point along $G$--$X$ and by 56.5\% at $X$. The modulation along $x$ distinguishes $xz$ from $yz$ even though their equilibrium moments are equal. At $X$ the $yz$ and $xy$ moments tilt farther than the total Fe moment, while the $x^2-y^2$ moment tilts less (SM, Sec.~S18).

Rotations of the crystal axes mix diagonal and off-diagonal elements of the Fe $d$ spin matrix. Constraining only the diagonal elements gives a spurious splitting between the equivalent cubic $X$ and $Z$ modes (SM, Sec.~S6).

\begin{table}[!htbp]\centering\small\setlength{\tabcolsep}{3pt}
\caption{Curvatures at $c/a=1.20$ on the $20^3$ grid in \ku\ per FeRh. The mixed term $C$ is defined in Sec.~S8 of the SM. The Rh constraint fixes the selected spatial moments.}
\label{tab:constraints}
\begin{ruledtabular}
\begin{tabular}{lrrrrr}
Mode & Relaxed & Fe rigid & Rh held & Both held & $C$\\\hline
$X$ & 40.07 & 62.71 & 78.44 & 96.24 & $-4.85$\\
$Z$ & 229.08 & 263.55 & 238.49 & 271.59 & $-1.38$\\
$M_{xy}$ & 134.24 & 177.79 & 161.31 & 202.99 & $-1.87$\\
$M_{yz}$ & 404.88 & 433.44 & 425.84 & 456.05 & $+1.65$\\
\end{tabular}
\end{ruledtabular}
\end{table}

At $X$, a common $d$ tilt with $s$ and $p$ free to relax accounts for 19.22 of the 22.65~\ku\ increase in curvature (Table~\ref{tab:constraints} and SM, Sec.~S6). At $M_{xy}$ the absolute increase is largest. Here forcing $s$ and $p$ to follow the $d$ tilt accounts for 37.10 of 43.55~\ku.

Fe orbital relaxation changes $J_{001}$ little but affects $K_X$ through the sum over all bonds. Let $\Delta J=J_{\rm relaxed}-J_{\rig}$, with zero on-site term in both transforms. At $\eta=1.20$, $\Delta J(G)=-12.69$ and $\Delta J(X)=+9.96$ meV. Since $K_X=J(G)-J(X)$, the two changes reinforce each other and lower $K_X$ by 22.65~\ku\ (Table~\ref{tab:constraints}).

\subsection{Origin of the axial bond reversal}

The sign reversal persists when all Fe orbital spins rotate together and the net and selected internal Rh moments are fixed. Under these constraints $J_{001}$ changes from $-44.26$ to $+3.61$ meV between $\eta=1$ and 1.20 [Fig.~\ref{fig:bonds}(b)]. The constraints leave Fe--Rh hybridization intact. With the Fe orbital tilts free to relax, the FM contribution from releasing the net Rh moment falls from 14.33 to 7.35 meV. This decrease opposes the reversal (SM, Sec.~S8).

Releasing both constraints increases $J_{001}$ by 15.85 meV in cubic FeRh and by 11.04 meV at $\eta=1.20$. Relaxation favors parallel alignment on this bond at both strains, but reduces the increase of $J_{001}$ on elongation by 4.81~meV.

\section{Spin-wave softening}
\label{sec:scale}

\subsection{The spectral peak and its two restoring forces}
The two static tilt patterns at a given magnetic wave vector are coupled during precession. For a single Fe spin per chemical cell with fixed moment $M$ and $g=2$, the linearized equations of motion give
\begin{equation}
 \hbar\omega_{\rm ad}(\qq)=\frac{2\mb}{M}
 \sqrt{K(\qq)K(\qq+G)} .
 \label{eq:ad}
\end{equation}
In Eq.~(\ref{eq:ad}) the projected Fe moment relates the restoring torque to the precession rate. The Fe loss spectrum, given by the imaginary part of the trace of the transverse Fe susceptibility, retains the electronic transitions in Eq.~(\ref{eq:bubble})~\cite{sand12}. In the constrained calculation we fix the selected Rh moments throughout the oscillation.

Equation~(\ref{eq:ad}) gives 175 meV at cubic $X$, compared with a spectral maximum at 143.5 meV. At $\eta=1.20$ the adiabatic estimate and the spectral maximum agree at 83 meV for $X$ (SM, Sec.~S9) and differ by 19 meV for $Z$. The $X$ and $Z$ peaks are only 12.5 meV apart despite the large difference between $K_X$ and $K_Z$. The two factors in Eq.~(\ref{eq:ad}) partly compensate each other because $K_X<K_Z$ while $K_{M_{yz}}>K_{M_{xy}}$. A single peak energy cannot determine the two curvatures separately.

\wideplot{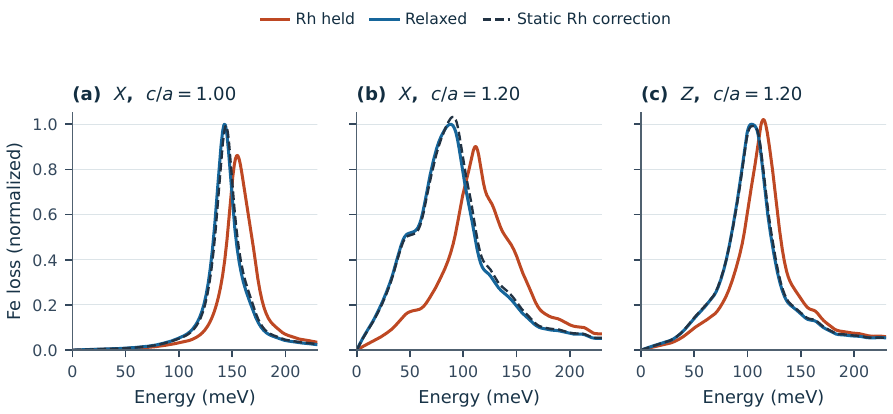}{Imaginary part of the trace of the Fe susceptibility. Within each panel the relaxed maximum sets the scale for all three curves. Section~S13 of the SM compares the two integration grids. The dashed curve uses the full frequency-dependent constrained response with the static correction for Rh relaxation from Eq.~(\ref{eq:release}). We use no fitted peak positions.}{fig:loss}

\subsection{Static contribution to the spectral shift}
A resonance on Rh would make the correction to the Fe restoring force frequency dependent. We test how much of the calculated peak shift follows from the static correction alone. In the two folded channels let $A(z)$ and $B_c(z)$ denote the $2\times2$ Fe susceptibilities with Rh free and with the selected Rh moments fixed, respectively. We retain the frequency dependence of $B_c(z)$ and approximate the change in inverse susceptibility by its static value,
\begin{align}
 D(0)&=M^2[B_c(0)^{-1}-A(0)^{-1}],\nonumber\\
 A_{\rm est}(z)&=[B_c(z)^{-1}-D(0)/M^2]^{-1}.
 \label{eq:release}
\end{align}
By construction, Eq.~(\ref{eq:release}) gives $A_{\rm est}(0)=A(0)$ at $z=0$ without broadening. Its accuracy near the peak tests whether the Rh correction can be treated as static.

With finer sampling at $\eta=1.20$, the relaxed $X$ peak moves from 83 to 88 meV. Constraining Rh on the finer grid raises the peak to 111.5 meV [Fig.~\ref{fig:loss}(b)]. Equation~(\ref{eq:release}) gives 90.5 meV and thus accounts for 21 of the 23.5 meV shift. Over 0--320 meV the integrated absolute difference between the reconstructed and relaxed spectra is 4.7\% of the integrated relaxed spectrum. In all eight cases in Sec.~S13 of the SM, the reconstructed peak lies within 2.5 meV of the relaxed maximum.

For this $X$ mode we hold the Fe polarization at its value at the relaxed peak. The axial $\ell=3$ Rh moment with weight $x(5x^2-3r^2)$ changes by less than 0.1\% in magnitude and by $0.50^\circ$ in phase from zero energy to the peak.

\subsection{Rh spectral weight at fixed Fe amplitudes}
We interchange Fe and Rh in Eq.~(\ref{eq:schur}) to suppress both transverse Fe amplitudes and integrate the remaining Rh spectral weight within $\pm20$ meV of the relaxed Fe peak. In the independent cubic calculation, the $yz$ and $x(5x^2-3r^2)$ channels retain 1.47\% and 0.066\% of their original weight, respectively. At $X$ for $\eta=1.20$ the corresponding fractions are 4.42\% and 0.25\%. Most of the Rh spectral weight in this window thus follows the Fe precession. Rh excitations outside this window remain possible.

\subsection{Comparison with neutron scattering and time-dependent theory}
\wideplot{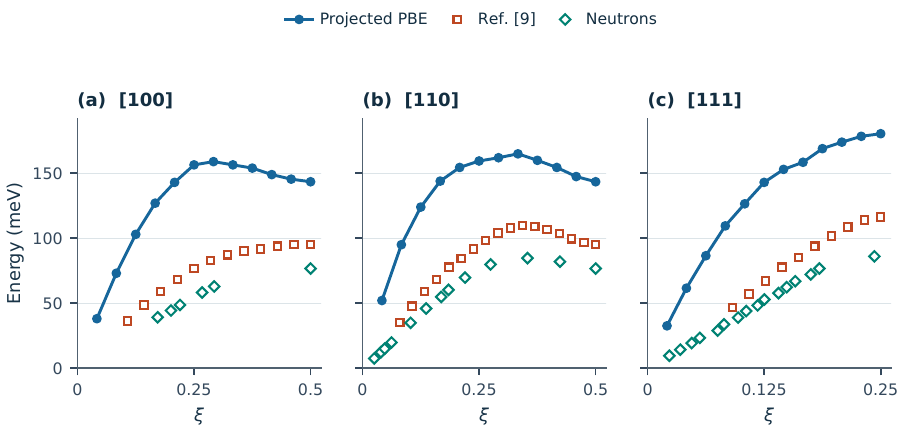}{Spin waves in cubic AFM FeRh at $(2\pi/a)\xi[h,k,l]$ from the magnetic BZ center. Filled circles mark projected PBE peaks. Open symbols are from Fig.~2(a) of Ref.~\cite{sand12}, including the neutron data of Ref.~\cite{castets}. The endpoints of (a) and (b) are equivalent in the magnetic BZ.}{fig:bench}

The projected PBE energies exceed the neutron values in all three directions (Fig.~\ref{fig:bench}). At $X$ we find 143.5 meV, compared with about 95 meV from time-dependent theory~\cite{sand12} and 77 meV from experiment~\cite{castets}. Along $[100]$ our peak reaches 159 meV at $\xi=7/24$ and then decreases toward $X$. Rescaling the entire dispersion to match Ref.~\cite{sand12} at $X$ would still give 104 meV at $\xi=1/4$, where that calculation gives 77 meV.

The static cost of constraining Rh is less sensitive to BZ sampling than the shift of the spectral maximum (SM, Secs.~S1, S9 and S13). Reproducing the shift within the projected response therefore does not establish the accuracy of the absolute peak energy.

Near the magnetic BZ center the spin-wave velocity depends on the ratio of the twist stiffness to the uniform transverse susceptibility~\cite{halperin}. Independent self-consistent calculations of the twist energy and canting response~\cite{gpaw,sandreview} reduce the estimated $[111]$ slope in the local density approximation (LDA) from 405 to 190~\slp. Replacing only the projected canting susceptibility lowers the estimate to 205~\slp, whereas replacing only the twist stiffness gives 374~\slp. The corresponding fit to the neutron data gives about 112~\slp\ over a finite wave-vector interval. The two electronic calculations also differ in their PAW datasets and LDA parametrizations (SM, Secs.~S14--S16 and S20).

\section{Transport in the \texorpdfstring{$G$}{G}-type antiferromagnet}
\subsection{Anisotropy of the intraband conductivity}

Electron and hole pockets of equal volume can carry very different currents. The intraband optical weight along axis $i$ depends on the squared velocity $v_i^2$ near the Fermi surface. We express this weight as $D_i=(\hbar\omega_{p,i})^2$, where $\omega_{p,i}$ is the unscreened plasma frequency (SM, Sec.~S22). Tetragonal symmetry gives $D_x=D_y=D_a$ and $D_z=D_c$.

\wideplot{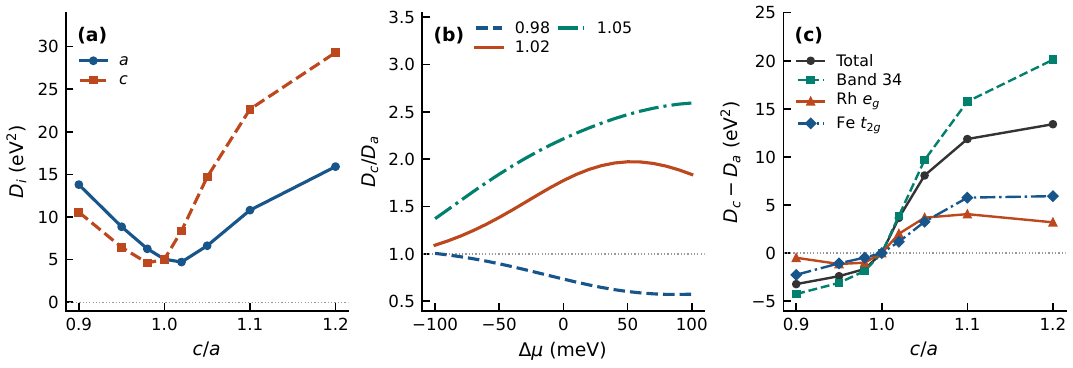}{Intraband response of $G$-type FeRh at fixed volume. (a) Basal and axial Drude weights at neutral filling. (b) Ratio for the three indicated values of $c/a$ as the chemical potential shifts at fixed bands. (c) Band 34 and the two leading $d$-orbital contributions near $c/a=1$. The orbital projections include all bands and overlap with the band-34 contribution. Lines connect calculated points.}{fig:optical}

In cubic FeRh, band 34 forms six electron pockets along the cubic axes. We number the bands in order of increasing energy at each $\kk$. These pockets account for the reversal of $D_c-D_a$ across the cubic structure [Fig.~\ref{fig:optical}]. At $\eta=1.02$ they contribute $3.87$~eV$^2$ to the total of $3.66$~eV$^2$. The other bands partly offset this anisotropy. Weighting the states by their orbital character assigns 55\% of the total difference to Rh $e_g$ and 32\% to Fe $t_{2g}$. 

At $\eta=1.05$, $D_c/D_a$ reaches 2.22, the largest neutral value among the eight structures. Lowering the chemical potential by 50 meV reduces the ratio to 1.84. Raising it by the same amount increases the ratio to 2.47. Polarization-resolved optical conductivity along $[100]$ and $[001]$ could test this prediction within the AFM phase. A common relaxation time gives $\sigma_{cc}/\sigma_{aa}=D_c/D_a$ in the dc limit. Anisotropic or band-dependent scattering can change this ratio.

\subsection{Magnetic scattering of conduction electrons}

To estimate how spin fluctuations relax the current, we weight each pair of electronic states connected by $\qq$ by the squared change in the velocity component along the current. Transitions between states with nearly equal velocity components contribute little to current relaxation even when many such pairs are available.

We represent each mode by its adiabatic energy [Eq.~(\ref{eq:ad})] and static susceptibility proportional to $1/K(\qq)$. Lowering the curvature increases the fluctuation amplitude and, at fixed partner curvature, lowers the excitation energy. Both changes increase the thermally weighted scattering sum $W_i$ for current along $i$. We keep the electronic bands fixed and approximate the squared spin-flip matrix element by the product of the Fe $d$ weights of the initial and final states (SM, Sec.~S23).

\wideplot{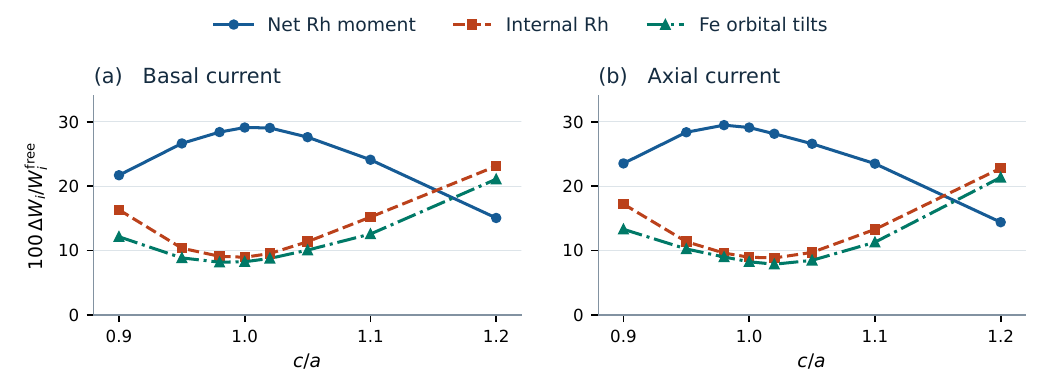}{Change in the calculated magnetic scattering weight at 300 K for current along (a) $a$ and (b) $c$. The ordinate is $100\,\Delta W_i/W_i^{\rm free}$ for each constraint. The two Rh contributions add. Table~S16 in the SM instead normalizes each change to its constrained value. We first allow the Rh spin density to redistribute at fixed zero net transverse moment (internal Rh), then allow the net moment to respond (net Rh). The separate Fe curve compares independent orbital tilts with a common Fe rotation, with Rh free in both cases. Lines connect the calculated $G$-type states.}{fig:magnetic}

In cubic FeRh, allowing a net transverse Rh moment accounts for 29\% of the relaxed scattering weight, compared with 9\% for redistribution within Rh at zero net moment [Fig.~\ref{fig:magnetic}]. In this model the two contributions reverse order between $c/a=1.10$ and 1.20 for both current directions (SM, Sec.~S23). At 1.20 the internal contribution reaches 23\% for basal current, while the net contribution falls to 15\%. The change is consistent with the softening at $X$, where the internal Rh response lowers the curvature even though the net Rh moment vanishes. At this distortion $G$ and $X$ are nearly degenerate. We follow the $G$ state throughout the comparison.

Both currents sample fluctuations throughout the BZ, so the large difference between the responses at $X$ and $Z$ has a smaller effect on the ratio of scattering weights. With the net transverse Rh moment held at zero at $c/a=1.05$, internal Rh relaxation increases $W_a$ and $W_c$ by 18.6\% and 15.2\%, respectively, relative to the state with the selected Rh moments held fixed. The larger increase for basal current reduces $W_c/W_a$ by 2.9\%. The size of the increase is sensitive to the long-wavelength part of the spectrum (SM, Sec.~S23) and to the assumed spin-flip matrix elements. An absolute magnetic resistivity requires the spin-flip vertices and the energy transferred in each scattering event.

\section{Conclusions}

In $G$-type FeRh the equilibrium spin density on Rh reverses sign across $z=0$. The transverse response to the $X$ modulation has the same sign on both sides. Spins that were antiparallel in equilibrium therefore tilt toward the same side. Both components reverse across $x=0$, so the Rh moment remains zero despite the local noncollinearity. Independent VASP rotations at $c/a=1.20$ reproduce the dominant reflection symmetry of the transverse Rh response.

Tetragonal strain makes the axial and in-plane Fe--Fe exchange interactions inequivalent. The axial NN Fe--Fe interaction becomes FM on elongation, while the sum over bonds between adjacent staggered planes remains AFM. Near the cubic structure the NN bonds account for most of the initial splitting of the $X$ and $Z$ curvatures. The small value of $K_X$ at large elongation also requires more distant neighbors.

At $c/a=1.20$, relative tilts of the Fe orbital spins and redistribution of the Rh spin density reduce $K_X$ by nearly 60\% of its constrained value. Both processes also lower the cubic curvature. With one radial weight per selected Rh harmonic, the change in their combined contribution accounts for about 15\% of the softening on elongation (SM, Sec.~S8). The axial exchange changes sign even with both constraints imposed.

The difference between a small rotation and a change of magnetic order is most pronounced under compression. The calculated $Z$ curvature about $G$ is positive while the collinear $Z$ state has lower total energy. Under elongation the $X$ and $G$ states approach degeneracy while the calculated $X$ curvature remains positive. The exchange parameters obtained near $G$ describe local restoring forces. The direct rotations leave the infinitesimal $K_X$ unresolved.

The projected excitation energies remain higher than the measured neutron energies in cubic FeRh. Within the projected response, most of the calculated Rh-induced spectral shift is reproduced by the static reduction in restoring force. In the adiabatic scattering model the net Rh moment contributes more than internal Rh redistribution in cubic FeRh. Their order reverses at $c/a=1.20$ for both current directions.

\begin{acknowledgments}
The work was supported by the U.S. Department of Energy, Office of Science, Basic Energy Sciences, Materials Sciences and Engineering Division. Ames National Laboratory is operated for the U.S. Department of Energy by Iowa State University under Contract No.~DE-AC02-07CH11358. This research used resources of the National Energy Research Scientific Computing Center (NERSC), a U.S. Department of Energy Office of Science User Facility supported under Contract No. DE-AC02-05CH11231.  

\end{acknowledgments}

\end{document}


\title{Supplemental Material for Tetragonal strain dependence of Fe exchange and noncollinear Rh spin density in FeRh}
\author{Weiyi Xia}
\author{Cai-Zhuang Wang}
\author{Vladimir Antropov}
\affiliation{Ames National Laboratory, Ames, Iowa 50011, USA}
\renewcommand\thesection{S\arabic{section}}
\renewcommand\thetable{S\arabic{table}}
\renewcommand\thefigure{S\arabic{figure}}
\renewcommand\theequation{S\arabic{equation}}
\renewcommand\thepage{S\arabic{page}}
\maketitle
\linespread{1.00}\selectfont
\raggedbottom
\setlength{\abovedisplayskip}{5pt}
\setlength{\belowdisplayskip}{5pt}
\setlength{\textfloatsep}{7pt}
\setlength{\intextsep}{7pt}

\section{Electronic structure and response functions}
The magnetic cell has primitive translations $(0,a,c)$, $(a,0,c)$ and $(a,a,0)$, with Fe at the origin and $(a,a,c)$. We keep $a^2c=(2.990\,\A)^3$ fixed.

For the strain series we used the Perdew--Burke--Ernzerhof (PBE) functional in scalar-relativistic calculations with Quantum ESPRESSO (QE) 7.6 and projector augmented-wave (PAW) data for Fe and Rh from PSLibrary 1.0.0. We used 52/416 Ry wave-function and density cutoffs, 0.01 Ry cold smearing and a $6^3$ magnetic grid. We folded the same 432 chemical wave vectors into each magnetic Brillouin zone (BZ). Selected checks used an $8^3$ source mesh or 72/576 Ry cutoffs. We integrated the projected response on $16^3$ grids for exchange and combined constraints, $20^3$ for main-text Table~I and $24^3$ for the strain series and comparisons with collinear energies and neutron data. The collinear energies themselves use the self-consistent source meshes (Sec.~S2). We reconstructed the spectra on $24^3$ and $32^3$ integration grids with 8 meV broadening (Sec.~S13). At $\eta=1.20$ refining $24^3$ to $32^3$ moves the $X$ peak from 83 to 88 meV and reduces the Rh-induced shift from 32 to 23.5 meV. The static cost stays at 38.4~\ku.

We project the 68 bands per spin of the strain series onto 13 functions per atom (two $s$ functions, two shells of three $p$ functions each, and five $d$ functions). Before symmetry averaging, the projection reproduces the calculated bands through 1.5 eV above $E_F$. At each strain we use the same Fourier interpolation convention for the Hamiltonian and the spin-averaged PAW amplitudes. Eighteen all-electron partial waves per Rh enter the one-center response. We calculate the equilibrium density and elastic amplitudes from the plane-wave density with PAW corrections.

For a perturbation with wave vector $\qq$, the matrix element $V^a_{nj}$ connects $n\uparrow$ at $\kk$ and $j\downarrow$ at $\kk+\qq$. The projected spin-flip sum at complex energy $z$ is
\begin{equation}
 \Pi_{ab}(\qq,z)=\frac{2}{N_k}\sum_{\kk nj}
 \frac{(f_{n\uparrow}-f_{j\downarrow})V^a_{nj}V^{b*}_{nj}}
 {\epsilon_{j\downarrow}-\epsilon_{n\uparrow}-z}.
\end{equation}
For degenerate states the static occupation quotient reduces to $-f'(\epsilon)$. Unless specified otherwise, the Fermi width is 50 meV. We denote the transverse response matrix by $\mathbf X$ and its uniform and staggered scalar projections by $\chi_\perp$ and $\chi_{\rm st}$. The Fe loss spectrum is $\mathrm{Im}\,\mathrm{Tr}\,\mathbf X_{\Fe}$. At the BZ boundary we use $z=\hbar\omega+i\,8$ meV and locate the maximum by sampling the spectrum over 0--320 meV in steps of 0.5 meV.

The projected exchange field is $B=(H_\downarrow-H_\uparrow)/2$. For a site projector $P_i$ the rotation vertex is $\{P_i,B\}/2$. The unfolded rotation coordinate includes the sublattice sign. To obtain $L$ we subtract $\mathrm{Re\,Tr}(P_iB m_0)$ from the corresponding diagonal element of the field-rotation block of $\Pi$. Here $m_0$ is the equilibrium spin matrix and the trace includes the normalized $\kk$ sum. Eliminating the field rotations $\phi$ gives the response of the spin observables $s$,
\begin{equation}
 \mathbf X=L_{ss}-L_{s\phi}L_{\phi\phi}^{-1}L_{\phi s}.
\end{equation}
For a uniform rotation the field block has a zero mode. Away from the singular point, block inversion gives $[L^{-1}]_{FF}=(\mathbf X_{FF})^{-1}$, where $F$ selects the transverse Fe moments and all other amplitudes relax. We evaluate the left side directly at the Goldstone point, provided the coupled matrix is invertible. The uniform rotation then has zero inverse response. This procedure avoids inverting the singular field block in Eq.~(S2).

\section{Collinear energies and local stability}
In the A and A$'$ states, the Fe spins reverse from one plane to the next along $z$ and $x$, respectively. The corresponding wave vectors are $Z$ and $X$. The C state has wave vector $M_{xy}$. Table~\ref{tab:scan} compares the collinear energies, including that of the ferromagnetic (FM) state, relative to $G$ with the curvatures obtained from the static $\mathbf X^{-1}$ about $G$ at the same $\eta$.

\begin{tbl}{Collinear energies in meV per formula unit on the $6^3$ source mesh and relaxed curvatures in \ku\ on the $24^3$ electronic mesh. At $\eta=1$, cubic symmetry makes A and A$'$ equivalent.}{tab:scan}
\begin{tabular}{crrrrrrrr}
\toprule
 &\multicolumn{4}{c}{$E-E_G$}&\multicolumn{4}{c}{$K(\qq)$}\\
$\eta$ & A & A$'$ & C & FM & $X$ & $Z$ & $M_{yz}$ & $M_{xy}$\\\midrule
0.90 & -7.7 & 50.0 & 220.5 & 88.9 & 184.0 & 64.3 & 273.6 & 441.3\\
0.95 & 24.9 & 63.5 & 220.3 & 76.7 & 220.6 & 135.4 & 340.3 & 422.1\\
0.98 & 44.0 & 59.9 & 211.3 & 71.6 & 220.2 & 180.7 & 368.7 & 399.9\\
1.00 & 55.1 & 55.1 & 204.3 & 70.3 & 209.7 & 209.7 & 381.2 & 381.2\\
1.02 & 65.9 & 49.4 & 196.7 & 71.9 & 193.7 & 235.4 & 389.4 & 360.3\\
1.05 & 82.1 & 38.7 & 183.9 & 79.6 & 165.2 & 258.8 & 397.4 & 323.6\\
1.10 & 98.7 & 20.2 & 154.7 & 102.0 & 114.9 & 259.0 & 403.0 & 255.9\\
1.20 & 101.5 & -4.3 & 107.0 & 149.3 & 40.0 & 230.0 & 405.3 & 134.8\\
\bottomrule
\end{tabular}
\end{tbl}
Sphere moments are spatial integrals. The projected Fe moment is the trace of the Fe spin matrix and decreases from 3.23 to 3.07\,$\mb$ between $\eta=1$ and 1.20.
In the $G$ state the integrated Rh moment stays below $4\times10^{-5}\,\mb$ within $1.00\,\A$.

For a bilinear model with fixed spin lengths, a rotation from $G$ toward a second collinear order $Q$ gives
\begin{equation}
 \mathbf e_i=\hat{\mathbf z}\sigma_i^G\cos\alpha+\hat{\mathbf x}\sigma_i^Q\sin\alpha,
 \qquad E(\alpha)-E_G=\tfrac12 K_Q\sin^2\alpha .
\end{equation}

Table~\ref{tab:comparison} compares the collinear energies with $K_Q/2$ for two source meshes at fixed $24^3$ response sampling and 50 meV Fermi width.

\begin{tbl}{Test of the bilinear relation. Energies are in meV per FeRh. The last column is the difference between the direct and inferred endpoint energies. $N$ denotes the linear size of the source mesh.}{tab:comparison}
\begin{tabular}{cccrrr}
\toprule
$c/a$ & $Q$ & $N$ & $E_Q-E_G$ & $K_Q/2$ & $E_Q-E_G-K_Q/2$\\\midrule
0.90 & $Z$ & 6 & $-7.66$ & 32.13 & $-39.79$\\
0.90 & $Z$ & 8 & $-6.60$ & 32.81 & $-39.41$\\
1.20 & $X$ & 6 & $-4.31$ & 20.01 & $-24.33$\\
1.20 & $X$ & 8 & $-0.98$ & 19.60 & $-20.59$\\
\bottomrule
\end{tabular}
\end{tbl}

At $c/a=0.90$ the moments in a $1.00$~\AA{} sphere on the $6^3$ mesh are 2.951 and 2.985~$\mb$ in $G$ and $Z$. At $c/a=1.20$ they are 2.865 and 2.914~$\mb$ in $G$ and $X$. These values describe the endpoints only. They give no information on the rigidity of the moment at intermediate angles.

For a smooth branch containing both endpoints, define the restoring torque per formula unit by $\tau_Q=\partial E/\partial\alpha$. A consistent comparison on this branch would give
\begin{equation}
 E_Q-E_G-\tfrac12 K_Q
 =\int_0^{\pi/2}\!\left[\tau_Q(\alpha)-K_Q\sin\alpha\cos\alpha\right]d\alpha .
 \label{eq:pathcheck}
\end{equation}
A nonzero difference would measure the integrated departure from a bilinear torque if $K_Q$ were obtained as the small-angle limit of this same energy. In Table~\ref{tab:comparison} the curvature and the endpoint energies are obtained by different approximations. The finite-angle $X$-mode tests in Sec.~\ref{sec:vasp} provide energies and torques for the elongated crystal, although their numerical inconsistency still prevents this separation.

\section{Cubic reference and the zero-moment condition}
At the folded BZ boundary the two static Fe tilt patterns are $u_1=(1,-1)/\sqrt2$ and $u_2=(1,1)/\sqrt2$. For sublattice angles $\theta_A,\theta_B$, we define $\Theta^2=\theta_A^2+\theta_B^2$. The energy of pattern $\nu$ per two formula units is $K_\nu\Theta^2/2$. The main text uses the root-mean-square tilt $\theta=\Theta/\sqrt2$ and the energy per formula unit. Local response integrals and transverse density maps are normalized to unit $\Theta$. When the Fe orbital spins relax at fixed total tilt, $K_\nu=M^2/(u_\nu^\dagger\mathbf X_{\Fe}u_\nu)$.

\fig[.70]{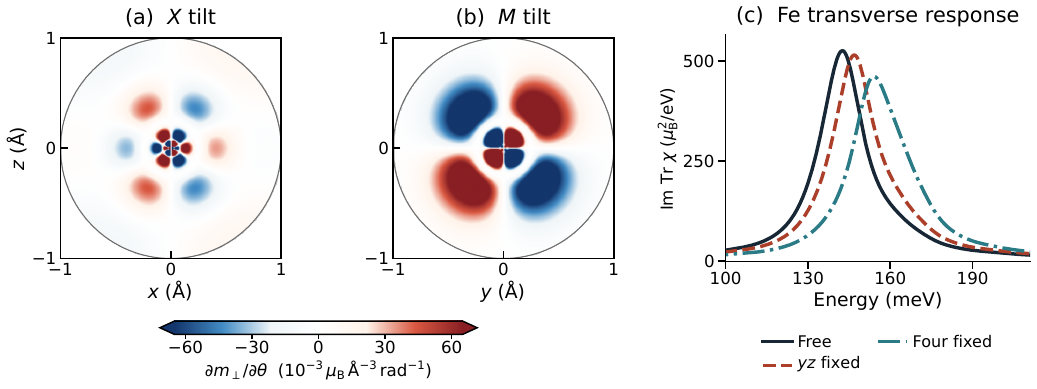}{Cubic Rh response to (a) the $X$ tilt in the $xz$ section and (b) the $M_{yz}$ tilt (labeled $M$) in the $yz$ section. (c) Fe loss spectra ($\chi=\mathbf X_{\Fe}$ on the ordinate) with Rh free, with only the $yz$ moment fixed and with all four cubic moments fixed. This independent cubic calculation uses 72/576 Ry cutoffs, 76 bands per spin and interpolation from a $10^3$ source grid to a $32^3$ integration grid.}{fig:cubic}

\begin{tbl}{Effect of suppressing individual spatial moments at $R=1.00\,\A$ in cubic FeRh. The curvatures are in \ku\ and the peaks in meV.}{tab:cubic}
\begin{tabular*}{.90\linewidth}{@{\extracolsep{\fill}}lrrr@{}}
\toprule
Weight held fixed & $K_X$ & $K_{M_{yz}}$ & Peak \\\midrule
None & 208.8 & 381.0 & 142.5\\
$x$ & 212.9 & 381.0 & 144.0\\
$yz$ & 208.8 & 398.3 & 147.0\\
$x(5x^2-3r^2)$ & 229.2 & 381.0 & 148.5\\
$yz(7x^2-r^2)$ & 208.8 & 387.7 & 143.0\\
All four & 233.2 & 401.8 & 154.0\\\bottomrule
\end{tabular*}
\end{tbl}

Independent collinear calculations test the reflection symmetries. Direct spinor tilts at the cubic BZ boundary did not converge. Section~S24 gives the finite-angle test for elongated FeRh using the Vienna Ab initio Simulation Package (VASP).

For fixed total Fe amplitude, the largest possible ratio of the net Rh response to the Fe amplitude is $\|\mathbf X_{\Rh,\Fe}\mathbf X_{\Fe,\Fe}^{-1}\|_2$. Summing over the full $8^3$ grid on $(1/2,t,0)$ gives a value below $4\times10^{-16}$ at $t=0,1/8,1/4,3/8,1/2$ and energies 0, 100, and 145 meV. At $(1/8,1/8,1/8)$ it is about 0.10. A particular magnon eigenvector can give a smaller ratio. In tetragonal FeRh the full sums at the axial boundaries and at $(1/2,1/6,0)$ give ratios below $10^{-12}$ at zero frequency and at the sampled peak.

\section{Angular moments and a test of Fe--Rh bond geometry}
We take $p$ along the modulation direction, with $(p,u,v)=(x,y,z)$ at $X$ and $(p,u,v)=(z,x,y)$ at $Z$. With $r^2=p^2+u^2+v^2$ and $\rr$ measured from Rh, define
\begin{equation}
 O_w(R)=\int_{r<R}w(\rr)\,\delta m_\perp(\rr)\,d^3r,\qquad
 w_1=p,\quad w_2=uv,\quad w_3=p(5p^2-3r^2),\quad w_4=uv(7p^2-r^2).
\end{equation}
The weights $w_1,w_3$ select the part odd under inversion about Rh, and $w_2,w_4$ select its even partner. For $X,M_{yz}$ the tetragonal distortion makes the two directions perpendicular to $p$ inequivalent, allowing additional moments with weights $w'_3=p(u^2-v^2)$ and $w'_4=uv(u^2-v^2)$. These moments vanish in the cubic limit and remain forbidden for $Z,M_{xy}$, where $u$ and $v$ are equivalent.

At $\eta=1.20$, constraining the $w_3$ moment alone raises $K_X$ by 29.25~\ku, compared with about 34.0~\ku\ for both $\ell=3$ moments. If the first moment is also fixed, adding the $w'_3$ constraint increases the cost from 33.91 to 38.38~\ku.

\noindent\textit{Prediction for equivalent Fe--Rh bonds.}\quad At fixed volume the nearest Fe--Rh separation is $a_0\eta^{-1/3}\sqrt{2+\eta^2}/2$, with $a_0=2.990\,\A$. Its derivative vanishes at $\eta=1$. In the bond model, each of the eight Fe neighbors induces the same axially symmetric profile on Rh along its bond direction. The Fe tilt pattern fixes the signs. The integral of a solid harmonic over one profile is proportional to that harmonic evaluated on the bond direction. The proportionality factor can depend on $\ell$ and strain but cancels in the double ratio $D$ if the profiles at $X$ and $Z$ are identical at each strain. Writing $O_j=O_{w_j}$, we obtain
\begin{equation}
 D=\frac{(O_3/O_1)_Z}{(O_3/O_1)_X},\qquad
 D_{\rm bond}=\frac{5\eta^2-3(2+\eta^2)}{5-3(2+\eta^2)},\qquad
 \left(\frac{O_{w'_3}}{O_3}\right)_{X,\rm bond}=\frac{1-\eta^2}{5-3(2+\eta^2)} .
\end{equation}

\fig[.70]{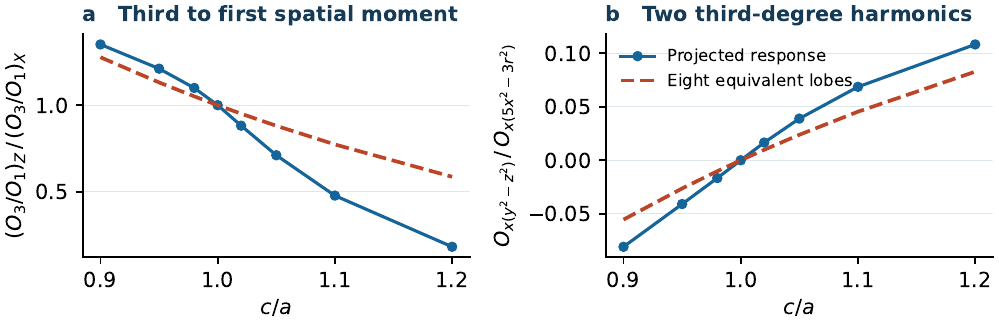}{Ratios of signed moments in the $1.00\,\A$ sphere. (a) Ratio $D$ for $Z$ and $X$. (b) Ratio of the two $\ell=3$ moments at $X$. Both geometric predictions use only the imposed lattice parameters.}{fig:geometry}

The moment with weight $w'_3$ changes sign at $\eta=1$, as predicted by the bond model. At $\eta=1.20$, however, both the $6^3$ and $8^3$ source meshes give $D=0.182$, compared with 0.586 for equivalent profiles. Relative to cubic FeRh the first moment at $Z$ increases by 43\%, while the magnitude of the third moment falls by 71\%. At this strain $D$ lies between 0.14 and 0.19 over the four sampled radii. The ratio $O_3/O_1$ is undefined at a radius where $O_1$ vanishes. This comparison cannot separate the effects of anisotropic Fe--Rh hybridization and more distant Fe neighbors.

\noindent\textit{Transverse spin density in parallel sections.}\quad Moving the section from the center of Rh to $y=0.25\,\A$ excludes the sharp peaks near the nucleus (compare Fig.~7 of the main text with Fig.~\ref{fig:offsetcuts}). The $\ell=3$ fraction is larger at $Z$ under compression and at $X$ under elongation.

\fig[.65]{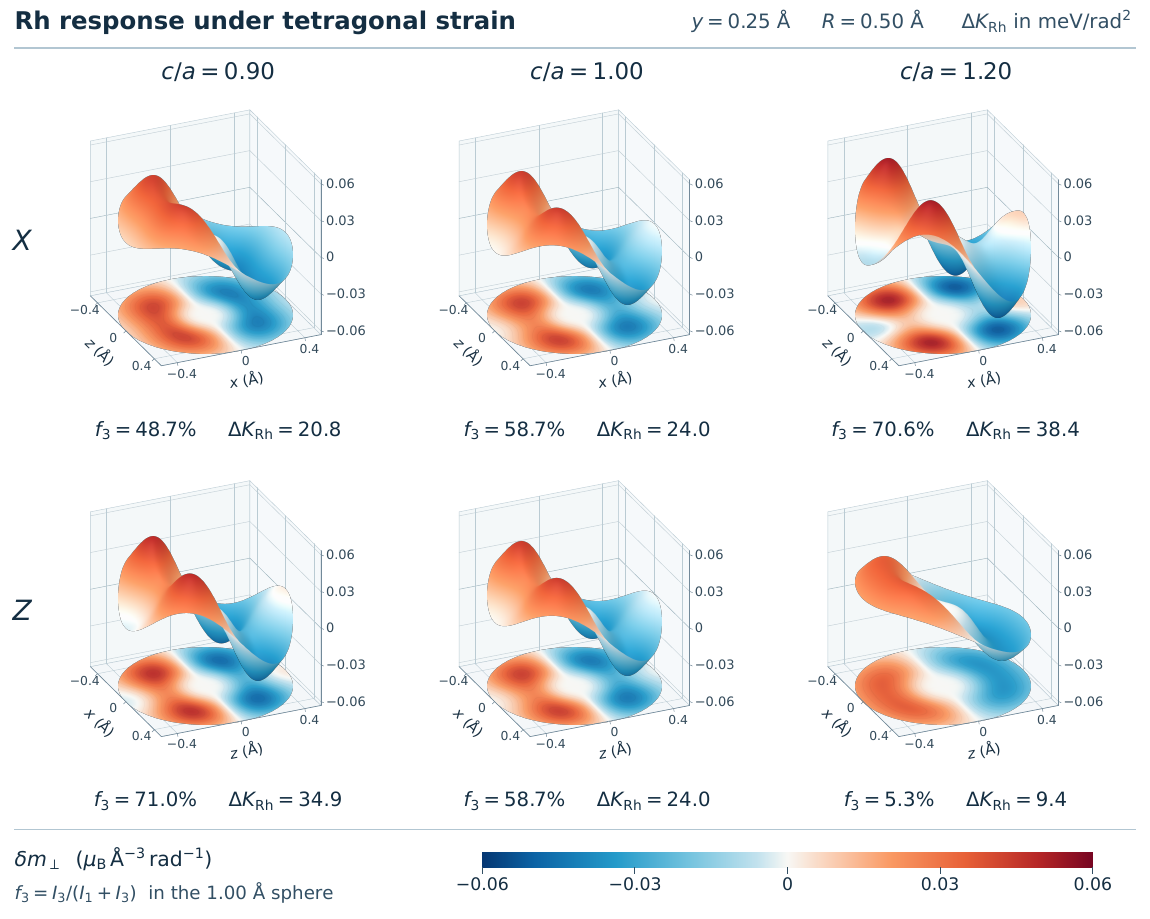}{Transverse Rh response per unit $\Theta$ at $y=0.25\,\A$ on disks of radius $0.50\,\A$ with a common linear scale. We evaluate $f_3=I_3/(I_1+I_3)$ and the odd Rh moments over the full $1.00\,\A$ sphere. Fixing these moments with one weight $r^\ell$ per harmonic raises the curvature by $\Delta K_{\Rh}$ per FeRh. The central and displaced sections use $6^3$ source and $24^3$ integration meshes at fixed volume.}{fig:offsetcuts}

\section{Radial dependence and orbital products on Rh}
In a fixed magnetic domain, cubic symmetry makes the first derivative of the equilibrium $xyz$ moment vanish under volume-preserving tetragonal strain. In a $1.00\,\A$ sphere, $\int xyz\,m_z(\rr)\,d^3r$ is $2.507\times10^{-3}\,\mb\A^3$ at $\eta=1$ and about $2.502\times10^{-3}\,\mb\A^3$ at both 0.98 and 1.02. A transverse modulation selects a propagation direction, so the induced density can change to first order in strain.

We integrate the squared magnitude of each angular component $\ell$ of the induced density over the $1.00\,\A$ Rh sphere and denote the result by $I_\ell$. In the Rh $s,p,d$ basis only $\ell=1,3$ contribute to the part of the density that is odd under inversion about Rh. The fraction $I_3/(I_1+I_3)$ is 58.7\% in cubic FeRh. At $\eta=1.20$ it increases to 70.6\% at $X$ and decreases to 5.3\% at $Z$. Excluding the inner $0.50\,\A$ gives 63.0\% and 3.9\%, respectively.

At $\eta=1.20$ tetragonal symmetry allows two $\ell=3$ moments at $X$ but only the axial one at $Z$ (Sec.~S4). Suppressing both at $X$ raises $K_X$ by 34.0~\ku, close to the 38.4~\ku\ for all selected odd moments. At $Z$, suppressing the $\ell=3$ moment raises $K_Z$ by only 1.7~\ku, whereas suppressing the first moment raises it by 7.7~\ku. In this basis only Rh $p$--$d$ products contribute to $\ell=3$. The $\ell=1$ component also contains $s$--$p$ products.

The equilibrium $xyz$ moment in cubic FeRh changes sign as the integration radius passes through $0.826\,\A$. In the cubic reference calculation, the transverse first moment at $X$ passes through zero near $0.926\,\A$. When the radial contributions cancel in one integral, constraining that integral costs no energy to second order, even though the induced density is finite.

\fig[.70]{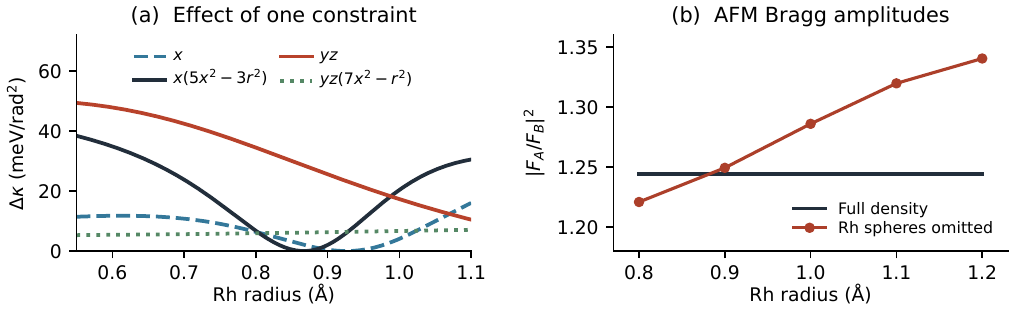}{Cubic FeRh. (a) Increase in Fe curvature when a single Rh moment is suppressed. (b) Squared ratio $|F_A/F_B|^2$ of the elastic antiferromagnetic (AFM) Bragg amplitudes at $\mathbf Q_A=(5/2,1/2,1/2)$ and $\mathbf Q_B=(3/2,3/2,3/2)$, which have equal lengths. We omit the Rh spheres only from the scattering integral and use the same self-consistent density for both curves.}{fig:radius}

\begin{tbl}{Increase of $K_X$ or $K_Z$ in \ku\ for different radial resolutions. The first row uses $O_w(1.00\,\A)$, the second adds $O_{r^2w}$ at that radius, and the third constrains $O_w$ at $0.80,0.90,1.00,1.10\,\A$. Each row is an independent calculation on the $24^3$ grid.}{tab:rad}
\begin{tabular}{lrrrrr}
\toprule
 &\multicolumn{2}{c}{$\eta=0.90$}& Cubic &\multicolumn{2}{c}{$\eta=1.20$}\\
Constraint & $X$ & $Z$ & $X=Z$ & $X$ & $Z$\\\midrule
One radial weight & 20.8 & 34.9 & 24.0 & 38.4 & 9.4\\
Two radial weights & 72.6 & 95.2 & 74.9 & 106.6 & 64.9\\
Four radii & 135.1 & 195.0 & 144.0 & 211.6 & 107.2\\
\bottomrule
\end{tabular}
\end{tbl}

At $\eta=1.20$ the difference between the curvature increases at $X$ and $Z$ grows from 29.0~\ku\ for one radial weight to 104.4~\ku\ for four radii. Fixing the integrals at four radii limits cancellation between shells at both wave vectors. We remove redundant constraints before inversion and use spatial moments throughout. Constraining individual pairs of radial projectors can make the inversion unstable.

\noindent\textit{Cancellation between partial waves.}\quad In the independent cubic calculation, the $d$--$d$, $s$--$d$ and $p$--$p$ products contribute $+6.99$, $-1.67$ and $-0.05$, respectively, to $O_{yz}$ in units of $10^{-3}\,\mb\A^2$ per normalized radian at $1.00\,\A$. The $s$--$d$ term cancels nearly one quarter of the $d$--$d$ contribution. An $\ell=3$ harmonic requires odd parity and a sum of orbital angular momenta of at least three. In the $s,p,d$ basis only $p$--$d$ products meet both conditions.

At $\eta=1.20$ the first moment at $Z$ is $4.80\times10^{-3}\,\mb\A$ per normalized radian. The $s$--$p$ and $p$--$d$ products contribute 2.89 and 1.91, respectively, in units of $10^{-3}\,\mb\A$ per normalized radian. These signed amplitudes add linearly. Their separate curvature costs need not add because the remaining amplitudes relax under each constraint.

\section{Fe orbital rotations and their coupling to Rh}
For two different Fe $d$ orbitals $a,b$, we represent the symmetric off-diagonal component by $(|a\rangle\langle b|+|b\rangle\langle a|)/\sqrt2$. With this normalization, the 15 squared components sum to the squared norm of the $d$ matrix, including both orders of each off-diagonal pair. Together with the $s$ and $p$ traces these 15 components give 17 Fe observables. Constraining only the diagonal elements produces an artificial 0.38~\ku\ splitting of $K_{\rig}$ between cubic $X$ and $Z$ on the $12^3$ grid. The symmetric off-diagonal components restore their equality to within $10^{-8}$~\ku.

\begin{tbl}{Response at $\eta=1.20$ on the $20^3$ grid. Diagonal orbital tilts are divided by the total Fe tilt. $D_d=\|\vv_d-\mm_d\|_{\rm F}/\|\mm_d\|_{\rm F}$ includes off-diagonal terms. The last two columns give the successive increases in curvature in \ku\ when the $d$ spins rotate together and the $s,p$ spins then follow them.}{tab:angles}
\setlength{\tabcolsep}{4.1pt}
\begin{tabular}{lrrrrrrrrrr}
\toprule
 & $s$ & $p$ & $z^2$ & $xz$ & $yz$ & $x^2-y^2$ & $xy$ & $D_d$ & $d$ cost & $s,p$ cost\\\midrule
$X$ & .857 & .303 & .978 & .983 & 1.103 & .947 & 1.082 & 6.15\% & 19.22 & 3.43\\
$Z$ & .714 & .235 & .979 & 1.063 & 1.063 & .906 & 1.116 & 7.49\% & 28.67 & 5.80\\
$M_{xy}$ & .739 & 3.069 & 1.020 & .938 & .938 & 1.017 & .962 & 3.55\% & 6.45 & 37.10\\
$M_{yz}$ & .558 & 2.250 & 1.039 & .962 & .920 & 1.010 & .992 & 4.80\% & 11.85 & 16.72\\
\bottomrule
\end{tabular}
\end{tbl}

At $\eta=1.20$ the relative $p$ tilt at $M_{xy}$ is large because the equilibrium $p$ moment used to normalize the transverse response is only $0.028\,\mb$. The largest relative distortion of the $d$ matrix occurs at $Z$, while the largest relative error in curvature occurs at $X$. The energy cost depends on the inverse susceptibility as well as the size of the distortion.

We evaluate the slope of $K_Z-K_X$ near the cubic structure using a central difference between $\eta=0.98$ and 1.02 on the $16^3$ grid. The slopes in \ku\ per percentage point of $c/a$ are 20.24 (relaxed), 19.79 (rigid Fe), 18.06 (Rh moments held) and 17.74 (both constraints). Most of the initial splitting persists under this choice of constraints.

\section{Real-space exchange and range of the interaction}
On an $n^3$ chemical grid, $J_{ijk}$ includes periodic images every $n$ lattice spacings along each axis. We set the on-site term to zero after the transform since a constant shift cancels in $J(G)-J(\qq)$. Each entry is for one bond. Shell sums include all equivalent bonds.

\begin{tbl}{Relaxed exchange per bond in meV on the common $16^3$ grid. The last two columns are curvatures in \ku\ calculated on the same grid. The corresponding curvatures in Table~\ref{tab:scan} use a $24^3$ electronic mesh.}{tab:bonds}
\begin{tabular}{rrrrrrrr}
\toprule
$c/a$ & $J_{100}$ & $J_{001}$ & $J_{110}$ & $J_{101}$ & $J_{111}$ & $K_X$ & $K_Z$\\\midrule
0.90 & -13.72 & -47.36 & -1.49 & -0.21 & -17.52 & 183.9 & 64.0\\
0.95 & -20.95 & -40.17 & 0.23 & -0.13 & -17.56 & 220.5 & 135.6\\
0.98 & -25.53 & -33.57 & 0.37 & -0.04 & -17.55 & 219.9 & 180.6\\
1.00 & -28.41 & -28.41 & 0.11 & 0.11 & -17.53 & 209.4 & 209.4\\
1.02 & -30.85 & -22.88 & -0.26 & 0.29 & -17.56 & 193.5 & 235.1\\
1.05 & -33.54 & -14.43 & -0.57 & 0.36 & -17.67 & 164.7 & 258.5\\
1.10 & -36.23 & -1.97 & -0.12 & 0.05 & -17.95 & 114.5 & 259.0\\
1.20 & -38.20 & 14.65 & 1.84 & -0.79 & -18.20 & 38.3 & 229.3\\
\bottomrule
\end{tabular}
\end{tbl}

The first ten shells give $K_Z=230.1$ but $K_X=67.2$~\ku, 76\% above the full $X$ value. More distant bonds largely cancel this excess.

For the plane at $R_z=c$ the uniform and staggered sums are $U_z=\sum_{ij}J_{ij1}$ and $S_z=\sum_{ij}(-1)^{i+j}J_{ij1}$. Interchanging $x$ and $z$ gives the sums for the plane normal to $x$. At $\eta=1.20$, $U_x=-123.59$, $U_z=-76.06$, $S_x=-102.07$ and $S_z=-33.88$ meV on the $16^3$ grid. The body diagonals contribute with the same sign to $U_z$ and $S_z$ because $i+j$ is even for each of them. Direct one-dimensional transforms of the two axial paths reproduce the corresponding $12^3$ full-grid plane sums to within $10^{-8}$ meV.

We sum over the upper triangle of the orbital pair matrix and count each unlike pair twice. To resolve the relaxation term we Fourier transform $d_a^* H_{ab}d_b$ in this basis, where $d_a$ is the deviation from rigid rotation. We group the ten off-diagonal components together. The partition depends on the orbital axes and the order of the constraints.

\section{Separate tests of Fe and Rh relaxation}
Symmetry forbids a net transverse Rh moment in all four boundary patterns. At other wave vectors this moment can relax and hence contribute to individual exchange parameters. We Fourier transform the curvatures with Rh free, with its net moment fixed at zero, and with one radial integral per active harmonic also fixed at zero. The Fe orbital tilts relax in all three cases. The Hamiltonian retains Fe--Rh hopping and the equilibrium Rh polarization.

\begin{tbl}{Contributions to $J_{001}$ in meV. Starting with all selected Rh moments fixed, we release the internal moments first and then the net moment. Values on the $16^3$ grid are rounded after subtraction.}{tab:release}
\begin{tabular}{lrrr}
\toprule
 & Cubic & $\eta=1.20$ & Change\\\midrule
Rh integrals held & $-43.43$ & $+4.06$ & $+47.49$\\
Release internal integrals & $+0.69$ & $+3.24$ & $+2.55$\\
Release net moment & $+14.33$ & $+7.35$ & $-6.98$\\\midrule
Fully relaxed & $-28.41$ & $+14.65$ & $+43.06$\\\bottomrule
\end{tabular}
\end{tbl}

At $\eta=1.20$ on the $20^3$ grid, suppressing the $p$--$d$ part of the first and third moments raises $K_X$ and $K_Z$ by 34.89 and 3.08~\ku, respectively. Suppressing just the $\ell=3$ moments raises them by 33.96 and 1.70~\ku. The costs are similar at $X$ because the dominant $\ell=3$ response comes entirely from $p$--$d$ products.

For $J_{001}$, the contribution from releasing the net Rh moment decreases on elongation, while that from internal relaxation increases (Table~\ref{tab:release}). Although the net moment contributes to individual bonds, its contributions cancel in $K_X=J(G)-J(X)$.

\begin{samepage}
\noindent\textit{Relaxation energy and strain dependence.}\quad For independent Fe and Rh relaxation, the two curvature increases would add. At fixed total Fe tilt, rigid Fe orbital rotation changes the cost of suppressing the Rh response by
\begin{equation}
 C=K_{\rm both}-K_{\rm rig}-K_{\rm Rh\,held}+K .
 \label{eq:mix}
\end{equation}
\end{samepage}

At $\eta=1.20$ on the $20^3$ grid, the Rh constraint raises $K_X$ by 38.37~\ku\ when the Fe orbital spins can tilt independently and by 33.52~\ku\ when they rotate together. The sum of the separate increases exceeds the combined increase by 4.85~\ku\ (Table~I of the main text). At $M_{yz}$ the mixed term is positive and the sum underestimates the combined effect.

\wideplot{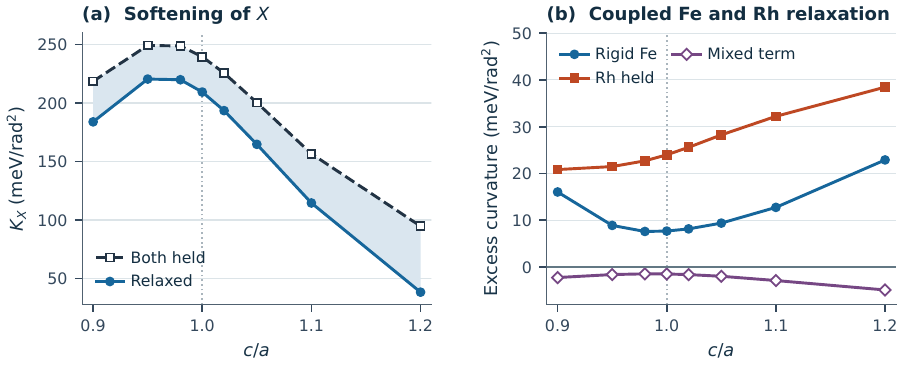}{Strain dependence of the $X$ curvature. (a) The shaded interval gives the decrease in curvature when both constraints are released. (b) Separate increases in curvature on imposing a common Fe rotation or fixing the Rh spatial moments, with the other degrees of freedom relaxed. Their sum plus the mixed term $C$ gives the shaded interval in (a).}{fig:coupling}

Let $P=K_{\rm both}-K$ denote the reduction in curvature when both constraints are released. Figure~\ref{fig:coupling} uses the same $16^3$ grid at every strain (Sec.~S1). With both constraints, $K_X$ rises from 209.42 to 239.62~\ku\ in cubic FeRh and from 38.25 to 94.70~\ku\ at $\eta=1.20$. In the elongated cell, relaxation thus reduces $K_X$ by $56.45~\ku$, or $59.6\%$ of its constrained value.

In cubic FeRh the reduction is already about $30.2~\ku$. Only the increase in $P$ contributes to the softening on elongation. Between $\eta=1$ and 1.20, $K_X$ falls by $171.16~\ku$ with both constraints released and by $144.92~\ku$ with both imposed. The difference, $26.24~\ku$, accounts for 15.3\% of the softening. The separate Fe and Rh costs increase by 15.19 and 14.46~\ku, while the mixed term changes by $-3.41~\ku$. This comparison fixes one radial weight for each selected Rh harmonic.

\section{Spectra and the adiabatic estimate}
Here $u_1,u_2$ denote the amplitudes of the two patterns defined in Sec.~S3. They are conjugate coordinates in the local precession model. For a projected spin length $S=M/(2\mb)$, the equations of motion $\hbar S\dot u_1=K_2 u_2$ and $\hbar S\dot u_2=-K_1u_1$ give $(\hbar\omega)^2=K_1K_2/S^2$. The frequency-dependent susceptibility calculation assumes neither a constant precession coefficient nor an isolated pole.

\begin{tbl}{On the $24^3$ integration grid, peak energies in meV. In the columns labeled Held, one radial moment per selected Rh harmonic is fixed throughout the oscillation. The fraction $f_3$ measures the $\ell=3$ share of the squared odd density in the $1.00\,\A$ sphere. $D$ is the double ratio in Sec.~S4.}{tab:peaks}
\begin{tabular}{rrrrrrrr}
\toprule
&\multicolumn{2}{c}{$X$}&\multicolumn{2}{c}{$Z$}&\multicolumn{2}{c}{$f_3$ (\%)}&\\
$\eta$ & Free & Held & Free & Held & $X$ & $Z$ & $D$\\\midrule
0.90 & 114.0 & 128.0 & 85.0 & 119.5 & 48.7 & 71.0 & 1.351\\
0.95 & 142.0 & 154.0 & 128.0 & 141.0 & 52.8 & 67.7 & 1.211\\
0.98 & 145.0 & 156.5 & 135.0 & 153.0 & 56.1 & 63.3 & 1.100\\
1.00 & 143.5 & 157.0 & 143.5 & 157.0 & 58.7 & 58.7 & 1.000\\
1.02 & 139.5 & 151.0 & 148.0 & 161.0 & 61.5 & 52.4 & 0.882\\
1.05 & 135.5 & 151.5 & 149.0 & 160.0 & 64.9 & 41.5 & 0.711\\
1.10 & 115.0 & 125.0 & 136.5 & 144.5 & 68.6 & 24.5 & 0.478\\
1.20 & 83.0 & 115.0 & 95.5 & 105.0 & 70.6 & 5.3 & 0.182\\
\bottomrule
\end{tabular}
\end{tbl}

\fig[.70]{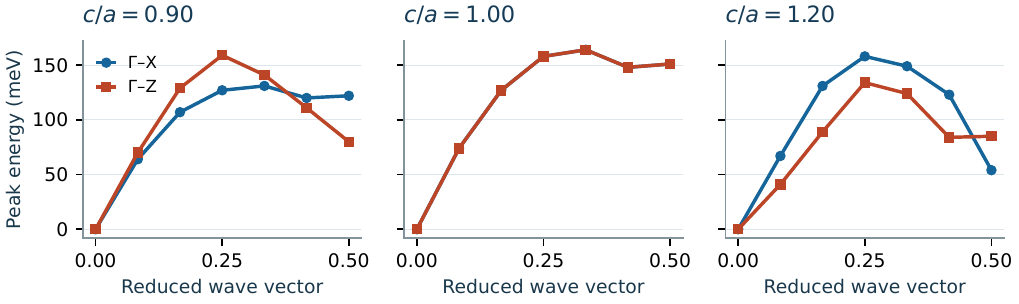}{Relaxed peak energies along $x$ and $z$ in reduced chemical coordinates. The $12^3$ grid underestimates the $X$ peak at $c/a=1.20$. Table~\ref{tab:peaks} gives the $24^3$ results.}{fig:disp}

\section{Convergence of the projected calculation}
\label{sec:checks}

At $\eta=1.20$ ($6^3$ source, $24^3$ integration), reducing the Fermi width from 50 to 25 meV changes $K_X$ from 40.03 to 38.28~\ku. The Rh constraint costs nearly the same static energy (38.38 and 38.59~\ku), but separates the peaks further. The relaxed peak falls from 83.0 to 78.5 meV while the constrained peak rises from 115.0 to 115.5 meV.

Raising the cutoffs to 72/576 Ry changes $K_X$ at $\eta=1.20$ by $+0.40$~\ku\ and leaves the axial exchange reversal intact.

At 72 Ry the A--G and A$\prime$--G differences at $\eta=0.90$ and 1.20 are $-7.90$ and $-4.13$ meV per FeRh. Only the latter is comparable to the change under mesh refinement (Sec.~S2).

\section{Basis dependence and consistency checks}
\noindent\textit{Orbital space and spatial constraints.}\quad In cubic FeRh (76 bands per spin, $10^3$ source and $32^3$ integration), the 52-orbital basis reproduces the bands through $E_F+1.5$ eV. Removing one diffuse $p$ shell per atom leaves 40 orbitals and narrows the window to $E_F+0.2$ eV.

\begin{tbl}{Cubic projection test. Curvatures and single-moment penalties are in \ku\ and the relaxed peak is in meV. The $x$ and $yz$ constraints apply to the $X$ and $M_{yz}$ patterns, respectively.}{tab:proj}
\begin{tabular}{rrrrrr}
\toprule
Orbitals & $K_X$ & $K_{M_{yz}}$ & $\Delta K_x$ & $\Delta K_{yz}$ & Peak\\\midrule
40 & 343.0 & 549.6 & 1.39 & 40.37 & 221.5\\
52 & 208.8 & 381.0 & 4.07 & 17.31 & 142.5\\\bottomrule
\end{tabular}
\end{tbl}

The smaller basis and narrower window together raise the cubic peak from 142.5 to 221.5 meV. This test cannot separate their effects.

The full static calculation uses 17 Fe observables, two rotation vertices and 38 Rh observables including separate partial-wave products. A separable numerical expansion of the occupation quotient permits fast Fourier summation. At six wave vectors on a $6^3$ mesh we compared all matrix entries with explicit band sums. Every absolute difference was below $5\times10^{-12}$ in the units of the corresponding matrix element.

The rigid Fe cost at elongated $X$ changes from 22.65 to 22.68~\ku\ between $20^3$ and $24^3$. Reconstruction and uniform-rotation errors on the full grids are below $10^{-8}$~\ku.

\section{Band filling and sensitivity to the Fermi width}
The magnetic cell contains two formula units. Adding $\delta n$ electrons per FeRh gives $33+\delta n$ electrons of each spin in the retained orbital space. At each strain we hold the lattice parameters and spin-polarized Hamiltonian fixed. For each filling we recalculate the chemical potential, orbital occupations, Fe spin matrix and diagonal subtraction in the field-rotation block. Chemical substitution can also change the potential and introduce disorder and local strain. We omit these effects.

\fig[.70]{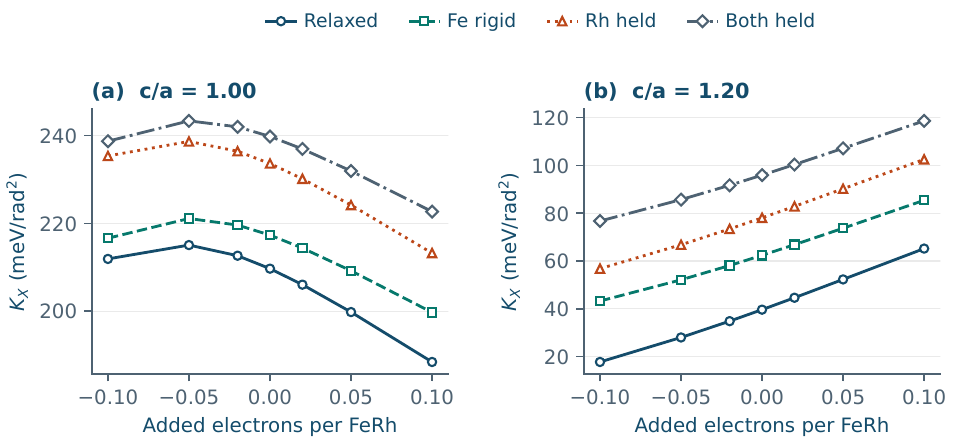}{Curvature of the $X$ mode at fixed band structure. The Fe constraint rotates the projected spin matrix as a whole. The Rh constraint suppresses the selected internal angular integrals. Each point uses a $32^3$ integration grid and a 50 meV Fermi width. The vertical scales differ.}{fig:fill}

The filling dependence of $K_X$ reverses with strain (Fig.~\ref{fig:fill}). Raising $\delta n$ from $-0.05$ to $+0.05$ softens the $X$ mode in cubic FeRh and stiffens it at $\eta=1.20$, even with both constraints imposed.

At $\eta=1.20$ this change in filling increases the Fe $xy$ occupation by 0.0133 electron and reduces its moment by $0.0101\,\mb$. The $3z^2-r^2$ occupation increases by only 0.0017 electron. The occupations alone do not determine the sign of the exchange response. The spin-flip matrix elements also enter.

At $\eta=1.20$, halving $w$ from 50 to 25 meV changes the relaxed curvature by 3.19~\ku. The cost of each separate constraint changes by at most 0.25~\ku. Elongation increases the cost of suppressing the Rh response even at $w=150$ meV.

\section{Static Rh relaxation and the Fe spectral peak}
In the two Fe channels at $\qq$ and $\qq+G$, let $A(z)$ and $B(z)$ be the complex $2\times2$ susceptibilities with Rh free and with the selected internal Rh moments fixed at zero, respectively. Here $B(z)$ corresponds to $B_c(z)$ in the main text and $z=\hbar\omega+i\gamma$. The net transverse Rh moment vanishes by symmetry in both channels.

To compare the cost of constraining Rh at zero frequency and at the Fe peak, we calculate the change in angular stiffness
\begin{equation}
 D(z)=M^2\left[B(z)^{-1}-A(z)^{-1}\right].
\end{equation}
Here $M$ is the projected Fe moment. Restoring the static contribution from Rh while retaining the full frequency dependence of the constrained Fe response gives
\begin{equation}
 A_{\rm est}(z)=\left[B(z)^{-1}-D(0)/M^2\right]^{-1}.
\end{equation}
We evaluate $D(0)$ without broadening. Since $A_{\rm est}(0)=A(0)$ by construction, we test the approximation at the peak of the Fe loss spectrum.

\begin{tbl}{Fe loss peak energies in meV at $\gamma=8$ meV with a 0.5 meV energy step. Both integration grids use the same $6^3$ self-consistent calculation. The error is the reconstructed peak energy minus the relaxed peak energy.}{tab:staticrel}
\begin{tabular}{cccrrrr}
\toprule
Grid & $c/a$ & Mode & Held & Free & Static release & Error\\\midrule
$24^3$&1.00&$X$&157.0&143.5&145.0&1.5\\
&1.20&$X$&115.0&83.0&84.0&1.0\\
&1.20&$Z$&105.0&95.5&96.0&0.5\\
&0.90&$Z$&119.5&85.0&86.5&1.5\\\midrule
$32^3$&1.00&$X$&154.5&143.0&144.0&1.0\\
&1.20&$X$&111.5&88.0&90.5&2.5\\
&1.20&$Z$&115.0&103.5&105.0&1.5\\
&0.90&$Z$&117.0&92.0&93.5&1.5\\
\bottomrule
\end{tabular}
\end{tbl}

We compare the static and dynamical corrections for the same Fe polarization. We choose the normalized eigenvector $u$ of $[A(z)-A(z)^\dagger]/(2i)$ with the largest eigenvalue at the relaxed peak. At $X$ for $c/a=1.20$ on the $32^3$ grid we obtain $u^\dagger D(0)u=36.35$ and $u^\dagger D(z)u=38.66+1.02i$ in \ku. The corresponding values for cubic $X$ are 22.83 and $25.57+0.01i$.

At fixed $u$ for $X$ in the elongated cell, the phase of the axial $\ell=3$ Rh moment changes by $0.50^\circ$ between zero energy and the peak, while its magnitude changes by less than 0.1\%. The reconstruction treats $D(z)$ as static and retains the frequency dependence common to $A$ and $B$.

For the loss spectra $L=\mathrm{Im}\,\mathrm{Tr}\,A$ and $L_{\rm est}=\mathrm{Im}\,\mathrm{Tr}\,A_{\rm est}$ over 0--320 meV, the relative difference $\sum_E|L_{\rm est}-L|/\sum_E L$ ranges from 2.1\% to 9.3\% across the eight cases. At $X$ for $\eta=1.20$ it is 4.7\% on the finer grid.

\section{Long-wavelength response from self-consistent spin spirals}
\noindent\textit{Reference energy for a rotating spin frame.}\quad We checked the inverse staggered response of cubic FeRh independently in the local density approximation (LDA) using GPAW 26.11.0~\cite{gpaw} and PAW data version 1.2.1 (8 Fe and 15 Rh valence electrons). We used 64 spinor bands per four-atom cell, a 340 eV cutoff and a 50 meV Fermi width. We neglected spin--orbit coupling (SOC). We folded the $N^3$ chemical Monkhorst--Pack grid into the magnetic cell. All six axis permutations preserve $[111]$. For conical spirals we retained both signs of $\kk$. For planar and axial spins, spin exchange and complex conjugation relate opposite momenta, with a sublattice translation in the axial case.

For a staggered spiral~\cite{sandreview} with displacement $\qq$ from $G$ and cone angle $\theta$, let $F(q,\theta)$ be the electronic free energy per FeRh. At $\theta=0$ the state is collinear but the rotating frame samples $\kk\pm\qq/2$. To cancel the reference shift due to the finite cutoff and mesh, we use
\begin{equation}
 \rho_{\rm pl}(q)=2[F(q,\pi/2)-F(q,0)]/q^2.\label{eq:spiral}
\end{equation}
At $q=0.07279$~\AA$^{-1}$ on the $8^3$ grid, the reference shifts by 0.4584 meV per FeRh. Using $F(0,0)$ instead of $F(q,0)$ raises the estimate from 802.6 to 975.6~meV\,\AA$^2$. Averaging over opposite twists leaves this shift unchanged because it is even in $q$.

\begin{tbl}{Planar spiral energy relative to the axial state at the same $q$. The slope $s$ uses the finite-$q$ ratio $\rho_{\rm pl}(q)$, $g=2$ and the uniform susceptibility on the same grid.}{tab:planar}
\begin{tabular}{ccrrr}\toprule
Grid & $q$ (\AA$^{-1}$) & $\Delta F$ (meV) & $\rho_{\rm pl}$ (meV\,\AA$^2$) & $s$ (meV\,\AA)\\\midrule
$8^3$&0.03640&0.53195&803.1&182.7\\
$8^3$&0.07279&2.12656&802.6&182.6\\
$12^3$&0.03640&0.56415&851.7&190.0\\
$12^3$&0.07279&2.24809&848.5&189.7\\
\bottomrule\end{tabular}
\end{tbl}

\noindent\textit{Staggered field and uniform field.}\quad We applied the penalty $\lambda|\mathbf M_i\times\hat{\mathbf u}_i|^2$ to each Fe sphere, with $\lambda=0.014$ eV/$\mb^2$ and target direction $\hat{\mathbf u}_i$ at angle $\theta_0$. Rh was unconstrained. For an angular energy $K\sin^2\theta/2$, balancing the restoring torque against the penalty torque at the actual tilt $\theta$ gives
\begin{equation}
 K=2\lambda M^2\frac{\sin[2(\theta_0-\theta)]}{\sin(2\theta)}.
\end{equation}
At small angles $K=M^2/\chi_{\rm st}$ for the staggered Fe moment. At $q=0.07279$~\AA$^{-1}$ on the $8^3$ grid, the $5^\circ$ and $10^\circ$ targets give tilts of $4.916^\circ$ and $9.835^\circ$. In meV\,\AA$^2$, $K/q^2$ is 792.0 and 793.3 from the torques, compared with 792.3 and 793.7 from the free energies after penalty subtraction. A linear fit of the torque estimates against $\sin^2\theta$ gives 791.5 at zero tilt.

A uniform transverse field of 1 meV/$\mb$ gives $\chi_\perp=96.24$ and 94.35~$\mb^2/\mathrm{eV}$ per FeRh on $8^3$ and $12^3$, respectively. On $12^3$, the two sphere contributions are 65.89 (Fe) and 25.67 (Rh) in these units. The interstitial spin density accounts for the remainder.

At a Fermi width of 150 meV the $8^3$ slope at $q=0.07279$~\AA$^{-1}$ falls to 127~meV\,\AA, assuming a regular low-frequency expansion and negligible damping. The smaller twist energy ($\rho_{\rm pl}=418$~meV\,\AA$^2$, $\chi_\perp=103.56~\mb^2/\mathrm{eV}$) accounts for most of the reduction. At 50 meV the larger stiffness increases the discrepancy with experiment.

\section{Long-wavelength spectra and the uniform susceptibility}
At $q=0.07279$~\AA$^{-1}$ the projected LDA calculation gives a slope estimate of 405~meV\,\AA. Substituting the stiffness from the $8^3$ conical spirals lowers this estimate to 361~meV\,\AA. Using the $8^3$ canting susceptibility as well gives 181~meV\,\AA. To isolate the effect of canting on the spectrum, we vary the cost of a uniform moment at fixed staggered curvature.

We use the same PBE PAW data for both the Perdew--Zunger parametrization of the LDA (PZ-LDA) and PBE. For PZ-LDA we used a $6^3$ magnetic grid, cutoffs of 52/416 Ry and 68 bands per spin. For PBE the corresponding settings were $10^3$, 72/576 Ry and 76 bands per spin. We retained 52 orbitals in both projections. The Fermi width for the response is 50 meV. We evaluated the matrix elements at fractional displacements from the integration mesh, using the mean of the two endpoint sums in the diagonal subtraction of Sec.~S1.

The vector $t$ measures the total transverse spin, including the Fe and Rh orbital traces. We normalize it so that $t^\dagger\mathbf X(0,0)t=\chi_\perp$ per FeRh and remove the uniform-rotation zero mode when evaluating this matrix element. The modified response is
\begin{equation}
 \mathbf X'(\qq,z)=\mathbf X(\qq,z)+
 \frac{j\,\mathbf X(\qq,z)t t^\dagger\mathbf X(\qq,z)}
 {1-j\,t^\dagger\mathbf X(\qq,z)t},\qquad
 j=\chi_\perp^{-1}-(\chi_\perp^{\rm sc})^{-1}.
\end{equation}
The self-consistent value $\chi_\perp^{\rm sc}=94.35~\mb^2/\mathrm{eV}$ from Sec.~S14 fixes $j$ independently of experiment. We use the same $j$ at all three wave vectors and all frequencies. Changing the cost of the uniform spin component leaves the static staggered curvature unchanged within numerical precision. 

\begin{tbl}{Projected Fe loss maxima along $[111]$ on a $24^3$ magnetic grid at $\gamma=1$ meV. $E$ and $E'$ are the peaks before and after changing the uniform term. The static estimate $E_{\rm st}$ uses the original total susceptibility and $\rho(q)=K(G+\qq)/q^2$. All energies are in meV.}{tab:small}
\begin{tabular}{lrrrrr}\toprule
Source & $q$ (\AA$^{-1}$) & $\rho(q)$ (meV\,\AA$^2$) & $E_{\rm st}$ & $E$ & $E'$\\\midrule
PZ-LDA &0.01820&1013&7.44&8.06&4.34\\
 &0.03640&1009&14.85&16.39&7.72\\
 &0.07279&993&29.47&31.17&15.70\\
PBE &0.01820&1087&7.73&7.95&4.16\\
 &0.03640&1084&15.43&15.74&7.98\\
 &0.07279&1066&30.61&30.84&15.92\\\bottomrule
\end{tabular}
\end{tbl}

The unmodified PZ-LDA and PBE susceptibilities are 24.24 and 24.12~$\mb^2/\mathrm{eV}$, respectively. The shift from $E_{\rm st}$ to $E$ due to frequency dependence is much smaller than the shift from $E$ to $E'$ due to the change in uniform susceptibility. At $q=0.03640$~\AA$^{-1}$ in PZ-LDA, changing $\gamma$ from 0.5 to 2 meV gives 16.19--16.62 meV for $E$ and 7.59--7.98 meV for $E'$. On $32^3$ at $\gamma=1$ meV the two peaks lie at 16.04 and 7.78 meV.

We fitted straight lines through the origin to the neutron data of Ref.~[4] as reproduced in Fig.~2(a) of Ref.~[9] (both references in the main text). The four points below 0.22~\AA$^{-1}$ in each direction span 0.075--0.185~\AA$^{-1}$ along $[110]$ and 0.085--0.204~\AA$^{-1}$ along $[111]$. The slopes are 105.2 and 112.4~meV\,\AA, respectively. The first $[100]$ point lies outside the fitting range.

\section{Electronic origin of the Fermi-width dependence}
To identify which transitions change the cubic stiffness as the Fermi width varies, we evaluated the long-wavelength derivative of the projected Hamiltonian at fixed electron number. The Fermi width $w$ changes only the occupations and the chemical potential in this calculation. The spectral broadening $\gamma$ is independent of $w$.

We define $h=(H_\uparrow+H_\downarrow)/2$. A prime on the Hamiltonian denotes a derivative with respect to $k_x$, including the atomic positions in the Bloch phases. With the symmetrized rotation vertex of Sec.~S1, the first-order spin-flip matrix element is that of $h'/2$, up to a phase. The second derivative in the spin-conserving channel is $H_\uparrow''/4$. Integration by parts over the periodic BZ gives the stiffness per FeRh,
\begin{equation}
\rho=\frac{1}{4N_k}\sum_{\kk nm}
\frac{f_n-f_m}{\epsilon_m-\epsilon_n}
\left(|\langle n\uparrow|H_\uparrow'|m\uparrow\rangle|^2
-|\langle n\uparrow|h'|m\downarrow\rangle|^2\right).
\end{equation}
Both states have the same $\kk$. The spin spectra are degenerate in the $G$ state, and the quotient for equal energies is $-f'$, where the derivative is with respect to energy. Cubic symmetry permits comparison with the small-$q$ limit along $[111]$ in Sec.~S15.

\fig[.70]{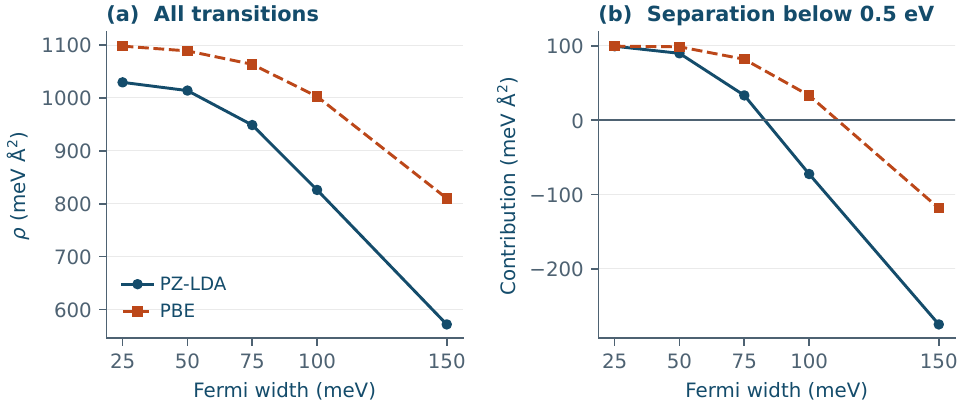}{Spin stiffness from the long-wavelength derivative in the projected cubic models on $40^3$ grids. (a) All transitions. (b) Signed contribution of pairs with $|\epsilon_m-\epsilon_n|<0.5$ eV, including the equal-energy limit. The cutoff limits the energy difference between the states, irrespective of their distances from the chemical potential.}{fig:w}

When $w$ decreases from 150 to 50 meV, $\rho$ increases by 442~meV\,\AA$^2$ in PZ-LDA and 279~meV\,\AA$^2$ in PBE. Pairs separated by less than 0.5 eV contribute 365 and 217~meV\,\AA$^2$, respectively. These contributions include 307 and 173~meV\,\AA$^2$ from the equal-energy limit. A further decrease from 50 to 25 meV raises $\rho$ by only 16~meV\,\AA$^2$ in PZ-LDA and 9~meV\,\AA$^2$ in PBE.

To resolve the orbital contributions, we replace one factor $V$ in each squared matrix element ($V=H_\uparrow^\prime$ or $h^\prime$) by $\{P_\alpha,V\}/2$ and take the real part of the product. The projectors $P_\alpha$ sum to unity. At 50 meV the Fe and Rh $t_{2g}$ terms contribute 322 and 363 of the PZ-LDA total of 1014~meV\,\AA$^2$. In PBE they contribute 336 and 374 of 1089~meV\,\AA$^2$. These orbital contributions depend on the basis. Hybridized states with Rh character contribute to the twist energy even when the net Rh moment vanishes.

\section{Scattering at two reciprocal lattice vectors of equal length}
The $M_{yz}$ transition density on Rh changes sign under either $y\to-y$ or $z\to-z$ and is even in $x$. These parities allow only $\ell=2,4$ in the cubic $s,p,d$ basis. The corresponding real angular functions can be taken proportional to $\hat r_y\hat r_z$ and $\hat r_y\hat r_z(7\hat r_x^2-1)$. We use the two-site normalization of Sec.~S3.

For a spherical integration region, the plane-wave expansion separates the angular dependence of the scattering amplitude from the radial integrals. With harmonics $Y_{\ell m}$ normalized on the unit sphere and real-space coefficients $m_{\ell m}(r)$, the Rh contribution at a fixed site is
\begin{equation}
 F_{\Rh}(\mathbf Q;R)=4\pi\sum_{\ell m}i^\ell Y_{\ell m}(\hat{\mathbf Q})
 \int_0^R r^2 j_\ell(Qr)\,m_{\ell m}(r)\,dr .
\end{equation}
We use real harmonics and spherical Bessel functions $j_\ell$ with $Q=|\mathbf Q|$. For $\mathbf Q_1=(0,3/2,3/2)$ and $\mathbf Q_2=(2,1/2,1/2)$ in units of $2\pi/a$, both squared lengths equal $(9/2)(2\pi/a)^2$. We omit the common Rh basis phase. At either vector the $\ell=2$ amplitude is proportional to $\hat Q_y\hat Q_z$. The $\ell=4$ amplitude contains the additional factor $7\hat Q_x^2-1$. The two amplitude ratios are therefore
\begin{equation}
 \frac{F_2(\mathbf Q_1)}{F_2(\mathbf Q_2)}=9,\qquad
 \frac{F_4(\mathbf Q_1)}{F_4(\mathbf Q_2)}
 =\frac{-9}{7(8/9)-1}=-\frac{81}{47}.
\end{equation}
Here $F_\ell$ includes the radial integral and $i^\ell$. Each ratio assumes a common sphere radius and a nonzero denominator. The $\ell=4$ contribution reverses sign, so the ratio for the sum can depart appreciably from 9 even when $F_4$ is small compared with $F_2$ at the first vector.

\begin{tbl}{Cubic Rh amplitudes in $10^{-3}\,\mb$ per normalized radian for $M_{yz}$ on the $10^3$ source and $32^3$ response grids. $F_{ij}$ denotes the contribution of degree $i$ at $\mathbf Q_j$. The last two columns use $A_j=F_{2j}+F_{4j}$.}{tab:ff}
\begin{tabular}{crrrrrr}
\toprule
$R$ (\AA)&$F_{21}$&$F_{41}$&$F_{22}$&$F_{42}$&$A_1/A_2$&$A_1-9A_2$\\\midrule
0.8&$23.734$&$-1.153$&$2.637$&$0.669$&$6.830$&$-7.173$\\
0.9&$26.050$&$-1.727$&$2.894$&$1.002$&$6.242$&$-10.747$\\
1.0&$26.803$&$-2.313$&$2.978$&$1.342$&$5.669$&$-14.392$\\
1.1&$26.737$&$-2.842$&$2.971$&$1.649$&$5.172$&$-17.683$\\
\bottomrule
\end{tabular}
\end{tbl}
At $R=1.00\,\A$ the amplitude ratio changes from 5.6688 to 5.6687 between the $24^3$ and $32^3$ response grids at fixed source. Varying the radius has a much larger effect (Table~\ref{tab:ff}). The cancellation of the $\ell=2$ term in $A_1-9A_2$ requires signed Rh amplitudes. Measured intensities contain interference terms, so their difference cannot isolate the $\ell=4$ amplitude.

\section{Wavelength dependence of the Fe orbital tilts}

\wideplot{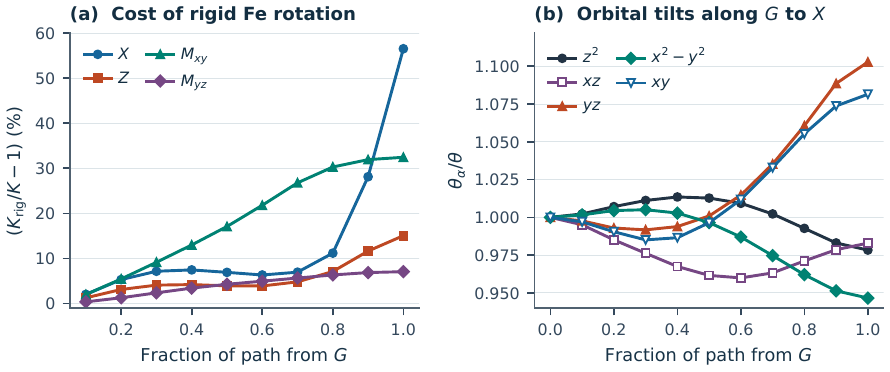}{Fe response at $c/a=1.20$ on a $20^3$ grid. (a) Relative error in the curvature for a rigid rotation along straight paths from $G$. Both curvatures vanish at $G$. (b) Diagonal Fe $d$-orbital tilts in units of the total Fe tilt on the path from $G$ to $X$. A ratio of unity corresponds to a common rotation. We use $z^2$ for $3z^2-r^2$.}{fig:departure}

At $\eta=1.20$, rigid rotation raises the curvature by 2\% at the first sampled point along $G$--$X$ and by 56.5\% at $X$. At $X$ the $yz$ and $xy$ moments tilt 10.3\% and 8.2\% more than the total Fe moment. The $x^2-y^2$ moment tilts 5.3\% less. Figure~\ref{fig:departure}(b) shows only the diagonal tilts. The rigid constraint in panel (a) also fixes the off-diagonal elements of the Fe $d$ spin matrix (Sec.~S6).

\section{Orbital contributions to the exchange between Fe sites}

For the expansion about $G$ we take $J>0$ for parallel alignment. Let $H$ be the inverse response in the Fe orbital basis, $\mm$ the equilibrium Fe spin matrix expressed as a vector, and $\ddm$ the difference between the relaxed response per unit tilt and $\mm$.

To separate the orbital contributions, we first rotate the equilibrium Fe spin matrix through a common angle. Let $\mathcal F_{\RR}$ denote the normalized Fourier transform from $\qq$ to $\RR$ with phase $\exp(-i\qq\cdot\RR)$. For orbital indices $a,b$, the rigid contribution and the total exchange are
\begin{align}
 J_{ab}^{\rig}(\RR)&=-\mathcal F_{\RR}[m_a^* H_{ab}m_b],\nonumber\\
 J_{\RR}&=\sum_{ab}J_{ab}^{\rig}(\RR)+\mathcal F_{\RR}[\ddm^\dagger H\ddm].
 \label{eq:pair}
\end{align}

The second term in $J_{\RR}$ is the Fourier transform of $\Delta K_{\Fe}$, the reduction in curvature due to relative orbital tilts. The individual orbital contributions depend on the local basis. Their sum plus this correction gives the exchange obtained from the total Fe response.

\wideplot{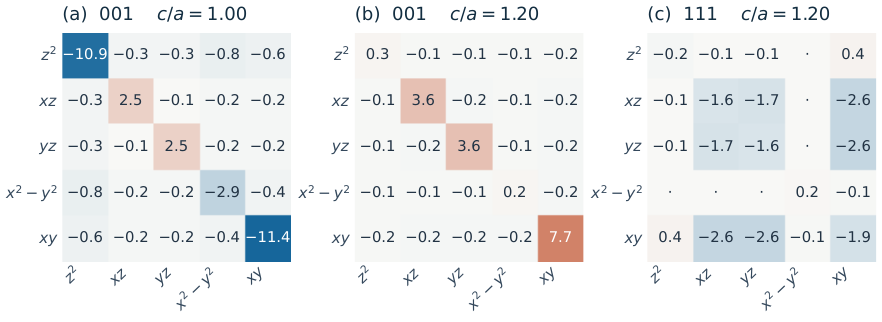}{Exchange between Fe $d$ orbitals in meV per ordered pair for rigid Fe rotation with Rh free to relax. (a) Cubic axial bond. (b) Axial bond and (c) body diagonal at $c/a=1.20$. Red and blue indicate FM and AFM terms on a common scale. Dots mark magnitudes below 0.05 meV. Both orders of unlike pairs enter the sum.}{fig:orb}

\begin{table}[!t]
\caption{Fe exchange in meV on the $16^3$ grid. Each orbital column sums over all partners, including $s,p$, in Eq.~(\ref{eq:pair}). The total includes the relaxation term. Orbital axes coincide with the crystallographic axes.}
\label{tab:rows}
\begin{ruledtabular}\setlength{\tabcolsep}{3pt}

\begin{tabular}{rlrrrrrrrr}

$c/a$ & Bond & $z^2$ & $xz$ & $yz$ & $x^2-y^2$ & $xy$ & $s+p$ & Relax. & Total\\\hline
0.90 & 001 & -33.85 & 3.71 & 3.71 & -6.04 & -11.85 & -2.31 & -0.73 & -47.36\\
1.00 & 001 & -12.81 & 1.60 & 1.60 & -4.46 & -12.82 & -0.63 & -0.89 & -28.41\\
1.10 & 001 & -1.36 & 1.86 & 1.86 & -1.94 & -2.50 & 0.32 & -0.20 & -1.97\\
1.20 & 001 & 0.62 & 3.05 & 3.05 & -0.31 & 7.02 & 0.69 & 0.51 & 14.65\\
1.20 & 100 & -12.96 & 5.22 & -6.49 & -24.49 & 2.97 & -2.58 & 0.14 & -38.20\\
1.20 & 111 & -0.01 & -6.01 & -6.01 & 0.00 & -6.77 & 0.02 & 0.57 & -18.20\\
\end{tabular}
\end{ruledtabular}
\end{table}

\section{Twist and canting at small wave vectors}

We measure $q$ from $G$ in inverse angstroms. The spin stiffness $\rho$ is the coefficient of $q^2$ in $K(G+\qq)$ at small $q$. Per FeRh, a slow twist of the unit staggered vector $\mathbf n$ costs $\rho|\nabla\mathbf n|^2/2$, and a small total transverse moment $\mathbf m_\perp$ costs $|\mathbf m_\perp|^2/(2\chi_\perp)$. Here $\chi_\perp$ is the uniform transverse susceptibility. Since $\mathbf m_\perp/(g\mb)$ generates rotations of $\mathbf n$, eliminating $\mathbf m_\perp$ gives the coefficient $\hbar^2\chi_\perp/(g\mb)^2$ of $|\dot{\mathbf n}|^2/2$ in the kinetic energy. For an isotropic antiferromagnet with a regular low-frequency expansion, the acoustic slope is~\cite{halperin}
\begin{equation}
 s=\lim_{q\to0}\frac{\hbar\omega}{q}
 =g\mb\sqrt{\rho/\chi_\perp}.
 \label{eq:hydro}
\end{equation}
We take $g=2$ and neglect damping in this estimate. The susceptibility in Eq.~(\ref{eq:hydro}) includes the Fe, Rh, and interstitial contributions.

The planar and small-cone estimates of $\rho$ agree within 2\% on the same electronic structure (Sec.~S14). Table~\ref{tab:compare} separates the effects of twist and canting.

\begin{table}[!t]
\caption{Cubic FeRh along $[111]$ at $q=0.07279\,\A^{-1}$ and a 50 meV Fermi width. Units are \ang\ for $\rho(q)$, \chiunit\ per FeRh for $\chi_\perp$, and \slp\ for the slope estimate. The spiral and field calculations use a $12^3$ chemical grid. The projection uses a $24^3$ magnetic grid. The two middle rows replace one projected quantity at a time in Eq.~(\ref{eq:hydro}).}
\label{tab:compare}
\begin{ruledtabular}\setlength{\tabcolsep}{3pt}
\begin{tabular}{llrrr}
Twist & Canting & $\rho(q)$ & $\chi_\perp$ & $s(q)$\\\hline
Projected & Projected & 992.8 & 24.24 & 404.8\\
Spiral & Projected & 848.5 & 24.24 & 374.2\\
Projected & Field & 992.8 & 94.35 & 205.2\\
Spiral & Field & 848.5 & 94.35 & 189.7\\
\end{tabular}
\end{ruledtabular}
\end{table}

A uniform field perpendicular to the Fe spins gives $\chi_\perp=94.35$~\chiunit\ per FeRh on the $12^3$ grid. The Fe and Rh spheres contribute 65.89 and 25.67~\chiunit, respectively. The Rh contribution alone exceeds the projected LDA susceptibility of the entire formula unit.

The projected slope estimate falls by 8\% if we replace only the twist energy by its self-consistent value and by 49\% if we replace only the uniform susceptibility (Table~\ref{tab:compare}). We used PZ-LDA~\cite{pz} with the PAW data of the PBE study for the projection. The self-consistent calculation differs in both the PAW data and the LDA parametrization. These differences prevent us from isolating the effect of the exchange-field projection on $\chi_\perp$.

\wideplot{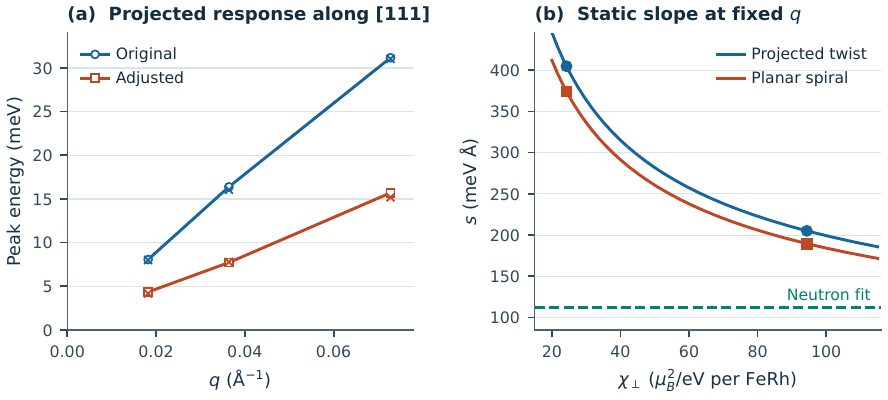}{Effect of the uniform susceptibility in cubic FeRh. (a) Projected LDA peak positions along $[111]$ before and after changing the uniform term of the inverse response. Open symbols and crosses use $24^3$ and $32^3$ integration grids, respectively, with $\gamma=1$ meV. (b) Equation~(\ref{eq:hydro}) with the two twist coefficients at $q=0.07279\,\A^{-1}$. Symbols give the combinations in Table~\ref{tab:compare}. The dashed line is a finite-range fit to the neutron data along $[111]$.}{fig:canting}
\noindent\textit{Frequency dependence at small wave vector.}\quad To separate the effects of canting and frequency dependence, we computed the projected LDA peak at three small wave vectors and repeated the calculation after adding $-j\,tt^\dagger$ to the inverse response. The vector $t$ and the field correction $j$ are defined in Sec.~S15. This replaces the projected uniform susceptibility $\chi_\perp$ by the self-consistent field value $\chi_\perp^{\rm sc}$ while preserving the static staggered curvature within numerical precision (Sec.~S15). The field calculation fixes $j$ independently of the measured spin-wave energies.

At $q=0.03640\,\A^{-1}$ the projected static estimate is 14.85 meV [Fig.~\ref{fig:canting}(a)]. Retaining the frequency dependence raises the peak energy to 16.39 meV on $24^3$ and 16.04 meV on $32^3$. With the modified uniform term the peaks fall to 7.72 and 7.78 meV, respectively. Lowering the cost of uniform canting shifts the peak much more than including the frequency dependence of the projected response. This test does not determine the dynamical kernel self-consistently.

\noindent\textit{Comparison of slopes and occupation dependence.}\quad Without SOC, cubic symmetry requires a common limiting slope. The neutron fits (Sec.~S15) probe larger wave vectors than either self-consistent spiral, even at the first $[111]$ point.

The self-consistent estimate of 190~\slp\ exceeds the $[111]$ fit by about 69\%. If the fitted slope represented the long-wavelength limit, keeping $\chi_\perp=94.35$~\chiunit\ would require $\rho\simeq298$~\ang. Keeping $\rho=848.5$~\ang\ would require $\chi_\perp\simeq269$~\chiunit. The slope fixes only $\rho/\chi_\perp$, leaving the two contributions undetermined. The Fermi width changes the occupations without accounting for thermal spin disorder. The smaller discrepancy at 150 meV therefore does not establish the low-temperature slope.

\section{Elastic and transverse Rh scattering amplitudes}

\wideplot{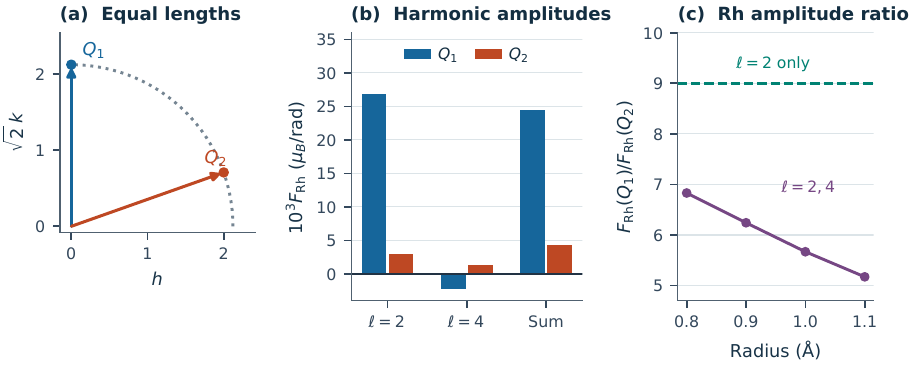}{Rh contribution to the static derivative of the magnetic scattering amplitude for $M_{yz}$ in cubic FeRh. (a) The two vectors in the $(h,k,k)$ plane have the same length. (b) Contributions of the two even harmonics for $R=1.00\,\A$. (c) Their combined amplitude ratio depends on the radius, but stays below the value 9 for a pure $yz$ response. The ratio refers to signed Rh amplitudes, before adding Fe and interstitial contributions.}{fig:form}

At fixed $|\mathbf Q|$, the angular dependence of the form factor probes the nonspherical part of the spin density. The elastic reflections $\mathbf Q_A=(5/2,1/2,1/2)$ and $\mathbf Q_B=(3/2,3/2,3/2)$ in cubic FeRh have equal lengths. The Rh site phase reverses the sign of the $xyz$ contribution between them.

The calculated elastic spin amplitudes per formula unit are 0.8048 and 0.7215\,$\mb$, including contributions of $-0.00187$ and $+0.01012\,\mb$ from the $1.00\,\A$ Rh spheres. Excluding these spheres from the scattering integral changes the squared ratio $|F_A/F_B|^2$ from 1.244 to 1.286. Fe and the interstitial spin density also contribute to the contrast. A single-crystal comparison requires corrections for domain populations, the magnetic polarization factor, and thermal motion.

For the $M_{yz}$ tilt, the two vectors defined in Sec.~S17 have the same Fe phase. The $\ell=4$ term reduces the signed Rh amplitude at $\mathbf Q_1$ and increases it at $\mathbf Q_2$ [Fig.~\ref{fig:form}(b)]. At $R=1.00\,\A$ the amplitudes are 0.02449 and $0.00432\,\mb$ per normalized radian. Their ratio is 5.67, compared with 9 for the $yz$ component alone. Section~S17 gives the combination of signed amplitudes that isolates the $\ell=4$ contribution in this expansion.

Neutron intensities depend on the squared magnitude of the total magnetic amplitude perpendicular to $\mathbf Q$, including interference between Fe and Rh. Predicting the inelastic intensity ratio requires their relative phase and the full frequency-dependent transition density.

\section{Intraband optical weight}

For a spatially uniform electric field, the group velocity $v_{ni}=\hbar^{-1}\partial\epsilon_{n\kk}/\partial k_i$ determines the current carried by a Bloch state. In SI units the unscreened plasma frequency is
\begin{equation}
 \omega_{p,i}^2=\frac{e^2}{\epsilon_0 V_{\rm mag}}
 \sum_{n,s}\left\langle v_{ni}^2
 \left(-\frac{\partial f}{\partial\epsilon}\right)_{\epsilon_{n\kk}}\right\rangle_{\kk}.
\end{equation}
The average covers one magnetic BZ, $V_{\rm mag}=2a^2c$ and $s$ counts both spin projections. We differentiate the Fourier interpolation of the projected PBE Hamiltonian. Within a degenerate subspace we take the trace of the square of the projected velocity. For the orbital analysis we weight each state by its probability in the indicated atomic orbitals. The cubic labels $e_g$ and $t_{2g}$ denote the same sets of real harmonics at every strain.

At each Fermi width we set the neutral chemical potential for 33 electrons per spin per magnetic cell. Rigid band shifts omit changes in potential and scattering due to substitution. We use shifted $112^3$ chemical grids at 25 meV and compare with the 50 meV width used for the transverse response.

\begin{center}
\begin{tabular}{rrrrr}
\toprule
$c/a$ & $D_a$ (eV$^2$) & $D_c$ (eV$^2$) & $D_c/D_a$ (25 meV) & $D_c/D_a$ (50 meV)\\
\midrule
0.90 & 13.804 & 10.573 & 0.766 & 0.778\\
0.95 & 8.855 & 6.447 & 0.728 & 0.760\\
0.98 & 6.270 & 4.605 & 0.735 & 0.785\\
1.00 & 5.050 & 5.050 & 1.000 & 1.000\\
1.02 & 4.714 & 8.370 & 1.775 & 1.535\\
1.05 & 6.630 & 14.695 & 2.216 & 2.023\\
1.10 & 10.802 & 22.654 & 2.097 & 2.021\\
1.20 & 15.918 & 29.311 & 1.841 & 1.828\\
\bottomrule
\end{tabular}
\end{center}
The tabulated $D_a$ and $D_c$ use a 25 meV Fermi width. At neutral filling, changing the integration grid from $80^3$ to $112^3$ changes the 25 meV ratios by at most 0.011. Replacing the $6^3$ source grid by $8^3$ changes the ratio by less than 0.001 at $c/a=0.90$ and reduces it from 1.841 to 1.838 at 1.20. At the two extreme distortions we follow the $G$ branch even where another collinear order has lower energy.

\section{Magnetic scattering and the Rh constraints}

We estimate the relative change in current relaxation when the spin density is allowed to respond to an Fe tilt. For an electron in band $n$ we write $g_{n\kk}=-\partial f/\partial\epsilon_{n\kk}$ and denote its Fe $d$ probability by $p_{n\kk}$. In the quasielastic approximation, the electronic factor for current along $i$ is
\begin{equation}
 P_i(\qq)=\sum_{nm}\left\langle
 p_{n\kk}p_{m,\kk+\qq}\,g_{n\kk}g_{m,\kk+\qq}
 [v_{ni}(\kk)-v_{mi}(\kk+\qq)]^2
 \right\rangle_{\kk}.
\end{equation}
The two spin spectra coincide. Overall spin and velocity factors cancel in the ratios. The probability product retains orbital character but neglects the relative phases of the spin-flip amplitudes. We evaluate the correlations by Fourier transformation on a shifted $64^3$ chemical grid with a 50 meV Fermi width.

For a single pole with static weight proportional to $1/K$, the positive-frequency residue is proportional to $\hbar\omega_{\rm ad}/K$. Combining it with the thermal factor $x/\sinh^2 x$ gives, up to a common factor at fixed temperature,
\begin{equation}
 W_i=\sum_{\qq}'\frac{P_i(\qq)}{K(\qq)}
 \left(\frac{x_{\qq}}{\sinh x_{\qq}}\right)^2,\qquad
 x_{\qq}=\frac{\sqrt{K(\qq)K(\qq+G)}}{(M/\mb)k_{\rm B}T}.
\end{equation}
We recompute both curvatures for each constraint, keeping the projected Fe moment $M$ and $P_i$ fixed. The prime on the sum excludes $\Gamma$ and $G$ from the $16^3$ chemical grid. We reconstruct $K$ from bonds with each lattice index between $-7$ and 7. Temperature enters only the thermal factor.

Let $F$, $N$, $S$ and $R$ denote $W_i$ with all moments free, the net transverse Rh moment fixed at zero, the net and selected internal Rh moments fixed, and a common Fe rotation with Rh free, respectively. For each current direction the main text compares $(F-N)/F$, $(N-S)/F$ and $(F-R)/F$. The first two sum to $(F-S)/F$. The Fe comparison overlaps with the Rh response and is evaluated separately.

\begin{tbl}{Percentage increases relative to the corresponding constrained state at 300 K. The columns give $100(F/N-1)$, $100(N/S-1)$ and $100(F/R-1)$ for each current direction. Figure~12 of the main text uses the fully relaxed weight $F$ as the denominator for all three differences.}{tab:weights}
\begin{tabular}{rrrrrrr}
\toprule
&\multicolumn{2}{c}{Net Rh}&\multicolumn{2}{c}{Internal Rh}&\multicolumn{2}{c}{Fe relaxation}\\
$c/a$ & $a$ & $c$ & $a$ & $c$ & $a$ & $c$\\\midrule
0.90 & 27.7 & 30.8 & 26.3 & 29.0 & 13.8 & 15.3\\
0.95 & 36.3 & 39.6 & 16.4 & 18.9 & 9.7 & 11.4\\
0.98 & 39.7 & 41.8 & 14.6 & 15.8 & 8.9 & 9.9\\
1.00 & 41.0 & 41.0 & 14.5 & 14.5 & 9.0 & 9.0\\
1.02 & 40.9 & 39.1 & 15.5 & 14.0 & 9.6 & 8.5\\
1.05 & 38.1 & 36.2 & 18.6 & 15.2 & 11.2 & 9.3\\
1.10 & 31.7 & 30.7 & 25.0 & 21.0 & 14.4 & 12.7\\
1.20 & 17.7 & 16.8 & 37.4 & 36.3 & 26.7 & 27.2\\
\bottomrule
\end{tabular}
\end{tbl}

All 18 combinations of electronic weights (Fe $d$, Rh $d$, or unity), electronic grids ($48^3$ or $64^3$) and maximum bond indices (5, 6 or 7) give a crossover between $c/a=1.10$ and 1.20 for both currents. As fractions of the relaxed weight at 1.20, the internal Rh contributions are 20.4--23.4\% for basal and 21.8--23.2\% for axial current. The net contributions are 14.5--15.2\% and 13.3--14.6\%, respectively.

Excluding the surrounding $3\times3\times3$ blocks at $\Gamma$ and $G$ raises the internal Rh increases relative to $S$ at 1.05 to 33.3\% and 31.0\% for basal and axial currents. This sensitivity to long wavelengths leaves magnetic-grid convergence open.

\clearpage
\section{Independent VASP response and finite-angle rotations}
\label{sec:vasp}
\noindent\textit{Uniform rotation of the compensated Rh exchange field.}\quad The projected field $B=(H_\downarrow-H_\uparrow)/2$ enters the rotation vertex through $\{P_i,B\}/2$ (Sec.~S1). A uniform rotation acts on all of $B$, including the part localized on compensated Rh. Let $Y_{ab}(\qq)$ denote the static field--field response between the Fe and Rh rotation vertices, and let $C_{\Fe}$ denote the Fe local term obtained from the occupied spin matrix. For the normalized $X$ mode the uniform-rotation identity gives
\begin{equation}
 C_{\Fe}=Y_{\Fe\Fe}(0)+Y_{\Fe\Rh}(0),\qquad
 h_X=C_{\Fe}-Y_{\Fe\Fe}(X).
 \label{eq:vasp_contact}
\end{equation}
Here $0$ is the uniform rotation in the magnetic cell. With the scalar bare moment response $x_X$, the mixed moment--field response $g_X$, and the projected Fe moment $M$, elimination of the field rotation gives
\begin{equation}
 K_X=\frac{M^2 h_X}{x_X h_X+|g_X|^2}.
 \label{eq:vasp_inverse}
\end{equation}
The transverse moment amplitudes of the two Fe sites are normalized as $(1,-1)/\sqrt{2}$, and the corresponding field rotation angles as $(1,1)/\sqrt{2}$. The energy convention is $K_X\theta^2/2$ per FeRh, with the root-mean-square tilt $\theta$. The mixed Fe--Rh term in Eq.~(\ref{eq:vasp_contact}) is present even when the net Rh moment vanishes.

We used VASP with PBE, a cutoff of 340 eV, a Fermi width of 50 meV and no SOC. A projected representation with 36 orthonormal $s,p,d$ functions was constructed from 48 bands per spin on an $8^3$ source mesh using PAW radial overlaps and singular-value decomposition. All states through $E_F+1$ eV were retained. Higher bands were weighted by $[1+((E-E_F-1\,\mathrm{eV})/w)^4]^{-1}$ with $w=6$ eV in constructing the subspace. The Hamiltonian was interpolated using shortest lattice images. Table~\ref{tab:vasp_proj} compares this representation with the 52-orbital QE calculation.

\begin{tbl}{Effect of retaining the Rh contribution in the local term of Eq.~(\ref{eq:vasp_contact}). At $c/a=1.20$, $N\to n$ denotes the $N^3$ source and $n^3$ integration meshes. Curvatures are in \ku\ per FeRh. The finite-$X$ response and the electronic bands remain unchanged within each pair.}{tab:vasp_proj}
\begin{tabular}{llrr}
\toprule
Electronic structure & $N\to n$ & Full $K_X$ & $K_X$ with Fe-only local term\\\midrule
QE, 52 orbitals & $6\to24$ & 40.03 & $-31.58$\\
QE, 52 orbitals & $8\to24$ & 39.21 & $-31.82$\\
VASP, 36 orbitals & $8\to8$ & 19.47 & $-35.24$\\
VASP, 36 orbitals & $8\to24$ & 9.70 & $-45.03$\\
\bottomrule
\end{tabular}
\end{tbl}

The denominator in Eq.~(\ref{eq:vasp_inverse}) remains positive in these comparisons. Omission of the Fe--Rh contribution reverses the sign of $h_X$ and $K_X$ in both codes. On the $32^3$ integration mesh the VASP full result is $9.40$~\ku. Changing the retained window to 1.5 eV or $w$ to 4 or 8 eV gives $8.48$--$12.37$~\ku\ on the $24^3$ grid. A reduced 30-orbital representation omitting the Fe or Rh $p$ functions gives 78.15 or 134.50~\ku\ on $8^3$. Quantitative agreement requires further convergence of the orbital basis.

In a separate spherical PAW response calculation with JAMES, the inverse-response $K_X$ at $c/a=1.20$ is $-91.35$, $-59.20$ and $-75.83$~\ku\ on $6^3$, $8^3$ and $12^3$ self-consistent meshes with 32 bands per spin. Increasing to 48 bands per spin on the $8^3$ density gives $-62.99$~\ku. The spherical radii are 1.292 and 1.430~\AA{} for Fe and Rh. Using a common radius of $1.00$~\AA{} gives negative spherical results in both VASP and QE. Compensated Rh sites are excluded from the site-moment inversion to avoid division by the vanishing integrated moment. The omission of parts of the rotating Rh exchange field is a separate approximation from suppressing a selected component of the induced Rh spin density in Sec.~S5.

\clearpage
\noindent\textit{Direct constrained spin-density calculations.}\quad For the $G$-to-$X$ path [main-text Eq.~(9)] we used noncollinear VASP 6.6.1 at $c/a=1.20$ and $a^2c=(2.990\,\A)^3$ with fixed ions. The four-Fe, four-Rh cell spans $(2a,0,0)$, $(0,a,-c)$ and $(0,a,c)$. Folding a full $\Gamma$-centered $N^3$ mesh of the four-atom $G$ cell gives $N^3/2$ equally weighted points (864, 2048 and 6912 for $N=12,16,24$). We used PBE, standard Fe and Rh PAW data, $1.25\,\A$ integration radii and 50 meV Fermi--Dirac smearing (also 25 meV at $N=24$), without SOC or symmetry reduction.

The target Fe directions $\mathbf n_i(\alpha)$ have the transverse signs $(+,-,+,-)$ and the longitudinal signs $(+,-,-,+)$. Rh carries no constraining potential. We used $\lambda=0.4$, 1.6 or 6.4 eV/$\mb^2$ at 340 eV and 0.4 eV/$\mb^2$ at 500 eV. With the direction-only constraint (\texttt{I\_CONSTRAINED\_M} = 1), the total free energy per supercell is
\begin{align}
 \mathcal F_\lambda(\alpha)&= F_{\rm DFT}+E_p,\\
 E_p&=\lambda\sum_{i\in\Fe}
 \left|\mathbf M_i-(\mathbf M_i\cdot\mathbf n_i)\mathbf n_i\right|^2.
 \label{eq:vasp_penalty}
\end{align}
We integrate the spin density within $1.25\,\A$ of each Fe using the VASP radial weight to obtain $\mathbf M_i$. The constraint leaves its magnitude free. For the finite-angle energy estimate we subtract the penalty, $F_{\rm DFT}=\mathcal F_\lambda-E_p$, at the attained spin density. For each pair we use $\Delta F_\pm=[F_{\rm DFT}(\pm\alpha)-F_{\rm DFT}(0)]/4$, with the corresponding zero-angle run at the same numerical parameters. Let $t_\pm$ be the signed rms Fe tilt in radians and $\tau_\pm$ the signed slopes from the constraining field per FeRh. The reported finite-angle estimates are
\begin{align}
 \Delta F_{\rm even}&=(\Delta F_++\Delta F_-)/2,\\
 \Delta F_{\rm odd}&=(\Delta F_+-\Delta F_-)/2,\\
 K_X^{(E)}&=\Delta F_+/t_+^2+\Delta F_-/t_-^2,\\
 K_X^{(\tau)}&=(\tau_+-\tau_-)/(t_+-t_-).
 \label{eq:vasp_est}
\end{align}

\begin{tbl}{Rotations toward $X$ at 500 eV (\texttt{PREC} = Accurate), $\lambda=0.4$ eV/$\mb^2$. Widths are in meV, penalty-subtracted energies in meV per FeRh and curvatures in \ku\ per FeRh. The $N=12$ rows use an electronic convergence tolerance of $10^{-8}$ eV.}{tab:vasp_angles}
\begin{tabular}{rrrrrrr}\toprule
$N$ & $\sigma$ & $|\alpha|$ & $\Delta F_{\rm even}$ & $\Delta F_{\rm odd}$ & $K_X^{(E)}$ & $K_X^{(\tau)}$\\\midrule
12&50&$1.5^\circ$&-0.001952&-0.004722&-5.87&22.08\\
12&50&$3^\circ$&0.026937&-0.006873&19.87&15.56\\
12&50&$6^\circ$&0.101467&-0.009750&18.49&0.09\\
24&50&$3^\circ$&0.027194&-0.003476&20.06&18.08\\
24&50&$6^\circ$&0.117024&-0.010758&21.32&2.67\\
24&25&$3^\circ$&0.016286&-0.000420&12.04&16.35\\
24&25&$6^\circ$&0.086147&-0.008124&15.73&0.79\\
\bottomrule\end{tabular}\end{tbl}

\noindent\textit{Finite-angle estimates and the energy derivative.}\quad At 340 eV the results depend strongly on sampling. At 500 eV the energy estimates still depend on the Fermi width (Table~\ref{tab:vasp_angles}). At $N=12$ the odd term at the smallest tilt exceeds the even term in magnitude. A uniform $6^\circ$ rotation at $N=12$ leaves an even shift of 0.00968 meV per FeRh at a tolerance of $10^{-7}$ eV. This spurious shift was not subtracted.

At fixed $\lambda$, stationarity along a smooth electronic branch requires

\begin{equation}
 \frac{d(\mathcal F_\lambda/4)}{d\alpha}=
 -\frac{2\lambda}{4}\sum_{i\in\Fe}
 (\mathbf M_i\cdot\mathbf n_i)
 \left(\mathbf M_i\cdot
 \frac{d\mathbf n_i}{d\alpha}\right).
 \label{eq:vasp_torque_check}
\end{equation}
At fixed $\lambda$ we differentiate the full supercell free energy $\mathcal F_\lambda$, including the penalty. The centered difference $D_F$ and the field projection $D_T$ are both in meV/rad per FeRh.
\begin{align}
 D_F(\alpha;\delta)&=\frac{250[\mathcal F_\lambda(\alpha+\delta)-\mathcal F_\lambda(\alpha-\delta)]}{2\delta},\\
 D_T(\alpha)&=-250\sum_{i\in\Fe}(\mathbf M_i\cdot\mathbf n_i)
 \left(\mathbf P_i\cdot\frac{d\mathbf n_i}{d\alpha}\right).
 \label{eq:vasp_DFT}
\end{align}
\newpage
We define $\mathbf P_i=2\lambda[\mathbf M_i-(\mathbf M_i\cdot\mathbf n_i)\mathbf n_i]$ in eV/$\mb$. Since $\mathbf n_i\cdot d\mathbf n_i/d\alpha=0$, the projection gives Eq.~(\ref{eq:vasp_torque_check}) at stationarity. Angles are in radians. The factor $1000/4=250$ converts eV per cell to meV per FeRh. On a smooth stationary branch $D_F$ tends to $D_T$ as $\delta\to0$. The derivative of the even part is $[D(+\alpha)-D(-\alpha)]/2$.

At $6^\circ$ the slope of the even part of the free energy changes from 0.957 to 0.986 meV/rad per FeRh when $\delta$ decreases from $0.25^\circ$ to $0.125^\circ$. The field projection gives 0.00978 meV/rad per FeRh. Across $5.875^\circ$--$6.125^\circ$ the increase in the even part is 17.210~$\mu$eV per supercell compared with 0.244~$\mu$eV from Simpson integration of the fields. The field normalization satisfies $\sqrt{\sum_i|\mathbf P_i|^2/(\lambda E_p)}=2$ within 0.04 at all six points.

Nearly all the difference between the energy rise and the integrated field occurs between $3^\circ$ and $6^\circ$ (Fig.~\ref{fig:vasp_closure}). At $N=24$, the field integral through $6^\circ$ falls short by 40\% at 50 meV and 29\% at 25 meV. 

\fig[.79]{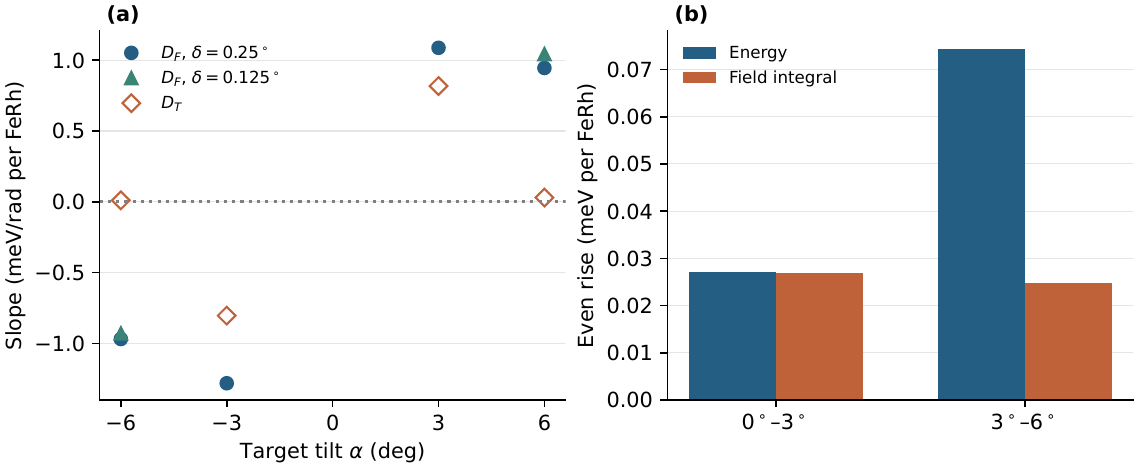}{Energy and field tests including the penalty at $N=12$, 500 eV and 50 meV. (a) Signed derivatives from centered energy differences and the Fe fields. (b) Even energy rises including the penalty and Simpson integrals of the slope of the even energy inferred from the fields at $1.5^\circ$ spacing.}{fig:vasp_closure}

\noindent\textit{Rh reflection symmetry.}

Within $1.00\,\A$ of each Rh site we formed $u=[m_x(+\alpha)-m_x(-\alpha)]/2$ on the smooth \texttt{CHGCAR} grid, excluding PAW one-center terms. We projected $u$ onto the component $P_Xu$ odd in $x$ and even in $y,z$ by averaging its eight reflected copies with the sign of the $x$ reflection. We averaged the four site fractions $\sum|P_Xu|^2/\sum|u|^2$ for each pair. At $N=24$ the fraction of squared amplitude averaged over four sites is 99.75--99.89\% across ten pairs. At $N=12$ and 500 eV the corresponding fractions for the full tilt-odd transverse density are 99.83\% and 99.93\% at $3^\circ$ and $6^\circ$. Both $\ell=1$ and $\ell=3$ have this parity.